\documentclass[letterpaper]{article} 
\usepackage{aaai2027}  
\usepackage{xspace}
\usepackage{amsmath,amssymb,mathtools,amsthm}
\usepackage{thm-restate}

\newtheorem{example}{Example}
\newtheorem{theorem}{Theorem}
\newtheorem{lemma}{Lemma}[section]
\newtheorem{observation}[lemma]{Observation}
\newtheorem{proposition}[lemma]{Proposition}
\newtheorem{definition}[lemma]{Definition}

\usepackage[hyphens]{url}  
\usepackage{graphicx} 
\usepackage{natbib}  
\usepackage{caption} 
\usepackage{algorithm}
\usepackage{algpseudocode}

\usepackage{color-edits}
\addauthor{TP}{blue}
\addauthor{MP}{magenta}
\addauthor{SK}{red}
\addauthor{BdK}{teal}
\newcommand{\tpc}[1]{{\TPcomment{#1}}}
\newcommand{\tpe}[1]{{\TPedit{#1}}}

\newcommand{\skc}[1]{\SKcomment{#1}}

\newcommand{\bdkc}[1]{\BdKcomment{#1}}
\newcommand{\bdke}[1]{\BdKedit{#1}}
\usepackage{newfloat}
\usepackage{listings}
\DeclareCaptionStyle{ruled}{labelfont=normalfont,labelsep=colon,strut=off} 
\floatstyle{ruled}
\newfloat{listing}{tb}{lst}{}
\floatname{listing}{Listing}

\usepackage{booktabs}

\newcommand{\EFone}{EF1\xspace}
\newcommand{\Goods}{M}
\newcommand{\Agents}{N}
\newcommand{\dist}{d}
\newcommand{\rep}{\rho}
\newcommand{\EFX}{EFX\xspace}

\newcommand{\PO}{PO\xspace}
\newcommand{\RR}{RR\xspace}
\newcommand{\MNW}{MNW\xspace}
\newcommand{\Aef}{\mathcal{A}_{\text{\EFone}}}
\newcommand{\Aefp}{\mathcal{A}'_{\text{\EFone}}}

\title{The Fragility of \EFone Allocations}
\author {
    Alexander Konev\textsuperscript{\rm 1}\corresponding \quad 
    Tomasz Ponitka\textsuperscript{\rm 2} \quad 
    Bart De Keijzer\textsuperscript{\rm 1} \quad  
    Maria Polukarov\textsuperscript{\rm 1}
}
\affiliations {
    \textsuperscript{\rm 1}King's College London \quad 
    \textsuperscript{\rm 2}Tel Aviv University\\
    \texttt{alexander.konev@kcl.ac.uk} \quad  
    \texttt{tomasz.ponitka@gmail.com
    } \quad  \texttt{bart.de\_keijzer@kcl.ac.uk} \quad   \texttt{maria.polukarov@kcl.ac.uk}
    }

\begin{document}

\maketitle

\begin{abstract}
Envy-freeness up to one good (\EFone) is the gold standard for fair division of indivisible goods. The central message of this paper is that \EFone can nevertheless be fragile: an arbitrarily small perturbation in one agent’s value for a single item can break \EFone, and even with only $n=2$ agents, restoring \EFone may require reallocating $1/3$ of all items in the worst case. Although there always exists an allocation that is \EFone both before and after the perturbation, identifying such an allocation requires knowing in advance which item’s value will change. We therefore establish a hierarchy of robustness among widely used 
fair-division rules. For maximum Nash welfare, 
the repair cost is tightly bounded by 1 for every $n\geq 2$ under infinitesimal 
perturbations, but rises to $m/2-O(1)$ under arbitrary perturbations, where $m$ is the number of goods. 
By contrast, for round-robin, 
the repair cost is $\Theta(n)$ in both regimes, depending on the number of agents, not goods.  

\end{abstract}


\section{Introduction}
The fair division problem concerns the allocation of a set of goods among a group of agents.
A fundamental and naturally defined variant 
of this problem concerns the case where goods are indivisible, and agents hold additive valuations over the goods.
This model captures applications such as assigning course seats to students or computational resources to research laboratories, where the objective is typically to find an allocation that satisfies an appropriate fairness criterion. One of the most prominent such criteria is \emph{envy-freeness up to one good (\EFone)}. An allocation is \EFone if every agent values their own bundle at least as much as any other agent's bundle after the removal of some good from that bundle.
\EFone allocations always exist and can be computed in polynomial time 
\cite{LiptonMarkakisMosselSaberi2004,Budish2011}.

Fair-division algorithms are typically analyzed under the assumption that the agents' valuations are known and remain fixed. In many applications, however, values may change after the allocation has been implemented: the quality of a good may only become apparent upon delivery, agents may acquire new information, or their priorities may shift. Experimental work furthermore suggests that formal fairness guarantees need not always coincide with participants' perceived satisfaction \cite{dupuis2009}.

\EFone allocations can be fragile to such changes in the valuation profile. Even an infinitesimal perturbation---where the value assigned by one agent to one good changes by an arbitrarily small amount---may break \EFone. Infinitesimal perturbations are arguably the smallest meaningful changes to a valuation profile: they preserve every strict comparison between bundles and can only influence how ties are broken (see Observation~\ref{prop:preserve_strict}). Although infinitesimal perturbations can break \EFone, their highly restrictive nature suggests that the resulting disruption should be limited.
We measure this disruption by the \emph{repair cost}: the minimum number of goods that must change owners to restore \EFone. 

We focus on repair as our primary metric. Even when reallocation is computationally straightforward, requiring every agent to return their bundle can be far more costly than reassigning only a subset of items while leaving the rest of the allocation largely intact. Repair also captures disruption after goods have already been delivered or resources committed, without accounting for affected agents or repeated intermediate transfers.  
Our goal is to assess the fragility of \EFone allocations under infinitesimal perturbations by determining how large this cost can be. In addition, we also consider arbitrary single-value perturbations, meaning changes to one agent’s value for one item that need not be small.

\paragraph{Our Contributions.}
We first observe that, under an infinitesimal perturbation, every allocation that is \EFone for the perturbed profile is also \EFone for the original profile (see Observation~\ref{prop:ef1_allocs_shrink}). Since an \EFone allocation exists for the perturbed profile, it follows that some allocation is \EFone under both profiles. More generally, we show that such a robust \EFone allocation exists under any single-value perturbation, where one agent's value for one good changes by an arbitrary amount (see Proposition~\ref{prop:best_ef1}).
However, selecting such a robust \EFone allocation requires knowing in advance which good's value will be perturbed (see Proposition~\ref{prop:ef1_but_without_identity}). Without this information, repairing a worst-case \EFone allocation may require reallocating a large fraction of the goods.

\begin{theorem}[Worst-Case \EFone Allocations]\label{thm:worst}
 There is a two-agent instance with $m\geq12$ goods, an \EFone allocation, and an infinitesimal perturbation with the repair cost of $\lfloor m/3 \rfloor$.
\end{theorem}


This fragility persists under stronger requirements, including \emph{envy-freeness up to any good (EFX)}, which strengthens \EFone, and \emph{fractional Pareto optimality (f\PO)}, which imposes an efficiency guarantee. In particular, there exists an EFX allocation whose repair cost, following an infinitesimal perturbation, is $\Omega(m)$ (Proposition~\ref{prop:efx_lower_bound}). Likewise, there is an allocation that is both \EFone and f\PO, for which the repair cost after an infinitesimal perturbation is $\Omega(m)$ (Proposition~\ref{prop:ef1_po_n_agents}).

Motivated by these strong negative results, we next examine \EFone allocations produced by two standard allocation rules: \emph{maximum Nash welfare (\MNW)} and \emph{round-robin (\RR)}. Both rules are known to produce \EFone allocations. 

Our first positive result shows that \MNW yields a constant repair cost under infinitesimal perturbations.

\begin{theorem}[Maximum Nash Welfare]\label{thm:MNW}
For every instance and every infinitesimal perturbation, the repair cost of an \MNW allocation is at most $1$, and this bound is tight.
\end{theorem}


Our second positive result concerns \RR allocations, for which the repair cost depends on the number of agents rather than the number of goods, which represents a substantial improvement over worst-case \EFone allocations.

\begin{theorem}[Round-Robin]\label{thm:RR}
For every instance and every arbitrary single-value perturbation that swaps at most two goods in the affected agent's ordinal ranking, the repair cost of an \RR allocation is $O(n)$. Moreover, this bound is asymptotically tight even for infinitesimal perturbations.
\end{theorem}

Our results establish a hierarchy of robustness to infinitesimal perturbations, with \MNW allocations being the most robust, followed by \RR allocations, followed by the general class of \EFone allocations being least robust. These bounds may be interpreted as measuring sensitivity to the tie-breaking rule, since infinitesimal perturbations preserve every strict comparison between bundles and can only break ties.

Beyond infinitesimal perturbations, we also consider arbitrary single-value perturbations.
The guarantee for \MNW allocations in Theorem~\ref{thm:MNW} relies crucially on the perturbation being infinitesimal: there exist instances and single-value perturbations in which \emph{every} \MNW allocation has repair cost as large as $m/2-O(1)$ (Proposition~\ref{prop:efx_mnw_large_perturbations}).
By contrast, the $O(n)$ guarantee for \RR in Theorem~\ref{thm:RR} continues to hold under arbitrary single-value perturbations.

Finally, we study two important special cases of additive valuations: bivalued preferences, under which every good has value either $\alpha$ or $\beta$, and lexicographic preferences, under which each agent values every good more than all lower-ranked goods combined. In both settings, we consider domain-preserving single-value perturbations that need not be infinitesimal.

\begin{theorem}[Special Cases]\label{thm:special}
There exists an instance with bivalued preferences, an \EFone allocation, and a single-value perturbation such that the repair cost is at least $\lfloor m/2-1\rfloor$.

For every instance with lexicographic preferences and every  single-value perturbation, the repair cost is at most $n$.
\end{theorem}



The two domains exhibit sharply different bounds: under bivalued preferences, restoring \EFone may require moving nearly half of the goods, whereas under lexicographic preferences, the repair cost depends only on the number of agents.

\paragraph{Related Work.}
The literature on indivisible fair division is extensive: see, for example, surveys by Amanatidis et al. \citeyearpar{AmanatidisEtAl2023Survey} and Aziz, Li, Moulin, and Wu \citeyearpar{AzizLiMoulinWu2022}.
The closest work to our round-robin case is that of Mutzari, Aumann, and Kraus \citeyearpar{MutzariAumannKraus2023}, who study resilience after environmental changes such as a good being lost or added and agents leaving or arriving, with positive \EFone restoration results tied to round-robin allocations.
Their model changes the set of goods or agents after an allocation has been executed; our main lower bound keeps both sets fixed and changes only one cardinal value.

A second dynamic line studies fairness while items arrive over time.
Aleksandrov and Walsh \citeyearpar{AleksandrovWalsh2020} survey online fair division.
He, Procaccia, Psomas, and Zeng \citeyearpar{HeProcacciaPsomasZeng2019} allow reallocations of previously allocated online items and minimize the resulting adjustments.
Cookson, Ebadian, and Shah \citeyearpar{CooksonEbadianShah2025} and Elkind, Lam, Latifian, Neoh and Teh \citeyearpar{ElkindLamLatifianNeohTeh2025} study temporal fair division across sequences of allocation rounds.
These works concern how allocations should be built or maintained during a temporal process.
In contrast, our model begins with a complete implemented allocation, then asks how far one must move from it after a valuation update.

Chandramouleeswaran, Nimbhorkar, and Rathi \citeyearpar{ChandramouleeswaranNimbhorkarRathi2025} study \EFone restoration in variable settings, including transfer-based restoration and hardness phenomena.
Igarashi, Kamiyama, Suksompong, and Yuen \citeyearpar{IgarashiKamiyamaSuksompongYuen2024} study reachability between \EFone allocations via sequential exchanges while maintaining \EFone along the path.
Yuen, Igarashi, Kamiyama, and Suksompong \citeyearpar{YuenIgarashiKamiyamaSuksompong2025} study reformation from an initial allocation to an \EFone allocation using exchanges, including minimum-exchange and worst-case bounds.
These exchange and restoration models measure transfer or exchange sequences; we measure the number of goods whose final owner differs from the implemented allocation, and we do not require intermediate allocations to remain \EFone.

Our valuation-update perspective is also related to work on uncertain or inaccurate preferences.
Li, Bei, and Yan \citeyearpar{LiBeiYan2022} study indivisible-resource allocation under original and uncertain preferences.
Murray, Kroer, Peysakhovich, and Shah \citeyearpar{MurrayKroerPeysakhovichShah2020} study robust market equilibria with uncertain preferences.
Dang et al. \citeyearpar{DangHalpernMakurPsomasSinghVerma2026} study fair division under inaccurate cardinal preferences and analyze envy guarantees, including for round-robin under bounded noise.
These works ask what fairness or welfare guarantees can be obtained when preferences are uncertain or measured noisily.
We instead assume that the revised valuation profile is known and ask how much physical recourse is unavoidable to restore exact \EFone.

Two additional lines are directly relevant to our work.
The two-agent $\lfloor m/2\rfloor$ upper bound follows from the existence of symmetrically \EFone allocations for two agents, due to Johnston and Kazachkov \citeyearpar{JohnstonKazachkov2024}.
Our round-robin section is connected to the broader literature on picking sequences, including the work of Gourv{\'e}s, Lesca, and Wilczy{\'n}ski \citeyearpar{GourvesLescaWilczynski2021} on fairness criteria induced by picking sequences.
We approach round-robin as a picking algorithm that induces a subclass of \EFone allocations of interest, with more desirable ``repairability'' than that of general \EFone allocations.

\paragraph{Organization.} We provide preliminaries in Section~\ref{sec:preliminaries}, and present our main contributions in Sections~\ref{sec:general},~\ref{sec:subclasses} and~\ref{sec:special}. In particular, we prove Theorem~\ref{thm:worst} in Section~\ref{sec:general}, Theorems~\ref{thm:MNW} and~\ref{thm:RR} in Section~\ref{sec:subclasses}, and Theorem~\ref{thm:special} in Section~\ref{sec:special}. We conclude with directions for future work in Section~\ref{sec:conclusion}. Subsidiary results and proofs are deferred to the appendix due to space limits. 

\section{Preliminaries}
\label{sec:preliminaries}
Let $\Goods=\{g_1,\ldots,g_m\}$ be a finite set of indivisible goods and let
$\Agents=\{1,\ldots,n\}$ be a finite set of agents.  An allocation is an ordered partition
$A=(A_1,\ldots,A_n)$ of $\Goods$, where $A_i$ is the bundle assigned to agent
$i$.  Each agent $i$ has a non-negative additive valuation function $v_i$, so that
\[
        v_i(S)=\sum_{g\in S}v_i(g)
        \qquad\text{for all }S\subseteq \Goods.
\]
A valuation profile is denoted by $v=(v_1,\ldots,v_n)$.  




An allocation $A$ is \emph{fractionally Pareto optimal} (f\PO) if there is no collection $x=(x_{ig})_{i\in\Agents,g\in\Goods}$ with $x_{ig}\in[0,1]$ and $\sum_{i\in\Agents}x_{ig}=1$ for every good $g$ such that $\sum_{g\in\Goods}x_{ig}v_i(g)\ge v_i(A_i)$ for every agent $i$, with strict inequality for at least one agent.

An allocation $A$ is \emph{envy-free up to one good}, or \EFone, under valuation
profile $v$ if for every ordered pair of distinct agents $i,j$, either
$A_j=\varnothing$, or there is a good $h\in A_j$ such that
\begin{equation}\label{eq:EF1}
        v_i(A_i)\ge v_i(A_j\setminus\{h\}).
\end{equation}
If, under any allocation $A$, the above inequality holds for some particular agent $i$ and all $j$, we may write that \emph{agent $i$ is \EFone} under $A$. 
It is \emph{envy-free up to any good}, or \EFX, if this inequality holds for every $h\in A_j$ with $v_i(h)>0$~\cite{CaragiannisEtAl2019}; hence \EFX implies \EFone. 
For additive non-negative valuations, the \EFone condition~(\ref{eq:EF1}) is equivalent to 
$v_i(A_i)\ge v_i(A_j)-\max_{g\in A_j}v_i(g)$ 
for every ordered pair $i\ne j$, with the convention that
$\max_{g\in\varnothing}v_i(g)=0$. 

A standard source of \EFone allocations for additive goods is the \emph{round-robin algorithm}; see, e.g., the surveys of Amanatidis et al.~\citeyearpar{AmanatidisEtAl2023Survey} and Aziz, Li, Moulin, and Wu~\citeyearpar{AzizLiMoulinWu2022}.
The algorithm works as follows.
The agents are visited cyclically 
according to a fixed order,
and each visited agent chooses her highest-ranked remaining good. The $i$th such cycle is called the \emph{$i$th round} of the round-robin algorithm. 
Ties, if any, are resolved by a fixed rule.
The resulting allocation is always \EFone.

The \emph{Nash welfare} of $A$ is $\prod_{i\in\Agents}v_i(A_i)$; an allocation maximizing this product is called a \emph{maximum Nash welfare} (\MNW) allocation.  
If every allocation has zero Nash welfare, the standard convention is to choose a largest set $S\subseteq\Agents$ that can simultaneously receive positive utility and then maximize $\prod_{i\in S}v_i(A_i)$~\cite{CaragiannisEtAl2019}. \MNW allocations are also known to be \EFone.

For two allocations $A=(A_1,\ldots,A_n)$ and $B=(B_1,\ldots,B_n)$ of the same
set of goods among the same set of agents, define the \emph{allocation distance}
\[
        d(A,B)=\frac12\sum_{i=1}^n |A_i\triangle B_i|.
\]
This is the number of goods that need to \emph{move} among agents in order to construct $B$ from $A$. Note that a
one-for-one \emph{exchange} moves two goods and therefore has distance $2$.
For an allocation $A$ and 
 nonempty collections of allocations $\mathcal{A}$ and
$\mathcal{B}$,
define
\[
        d(A,\mathcal{B})=\min_{B\in\mathcal{B}}d(A,B), \qquad  d(\mathcal{A},\mathcal{B})
        =\min_{A\in\mathcal{A}}d(A,\mathcal{B}).
\]

A valuation profile $v'=(v'_1,\ldots,v'_n)$ is a \emph{single-value
perturbation} of a valuation profile $v=(v_1,\ldots,v_n)$ if there exist an
agent $i$ and an item $g$ such that
$v'_{i'}(g')=v_{i'}(g')$ for every agent-item pair
$(i',g')\neq(i,g)$. Thus, $v'$ differs from $v$ only in agent $i$'s value for
item $g$.

We say that $v'$ is an \emph{infinitesimal perturbation} of $v$ if it is a
single-value perturbation affecting an agent-item pair $(i,g)$ and
$|v'_i(g)-v_i(g)|<\Delta_i(v)$, where
\[
\Delta_i(v)
=
\min\bigl\{
|v_i(S)-v_i(T)|:
S,T\subseteq M,\ v_i(S)\neq v_i(T)
\bigr\},
\]
with the convention that $\Delta_i(v)=+\infty$ if agent $i$ assigns the same
value to all bundles.
As captured by the following observation, an infinitesimal perturbation preserves every strict
comparison between bundles under agent $i$'s  valuation; 
it may only refine an original
indifference, making two bundles strictly ordered when they had equal value
under $v_i$.

\begin{observation}\label{prop:preserve_strict}
Let $v$ be an additive valuation profile, and let $v'$ be an infinitesimal perturbation of $v$.
Then, for every agent $i\in\Agents$ and all bundles $S,T\subseteq\Goods$,
if $v_i(S)<v_i(T)$ then $v'_i(S)<v'_i(T)$.
\end{observation}


When $v$ is the original profile and $v'$ is a perturbation of $v$, we write
\begin{align*}
\Aef
&=
\{B:B\text{ is \EFone under }v\}, \\
\Aefp
&=
\{B:B\text{ is \EFone under }v'\}.    
\end{align*}

\begin{observation}\label{prop:ef1_allocs_shrink}
Let $v'$ be an infinitesimal perturbation of an additive valuation profile $v$.
Then every allocation that is \EFone under $v'$ is also \EFone under $v$, i.e., $
\Aefp\subseteq\Aef$.
\end{observation}

Given $A\in\Aef$, we say that an allocation
$B\in\Aefp$ is an \emph{\EFone repair} of $A$, its \emph{recourse} is
$d(A,B)$, and the \emph{\EFone repair distance}  (or, \emph{cost}) is $d(A,\Aefp)$.

\section{General \EFone Allocations}\label{sec:general}

We start by showing that for any additive valuation profile and a single-value perturbation there always exists an allocation which is \EFone before and after an item's value is updated.

\begin{restatable}
    {proposition}{propbestefone}
\label{prop:best_ef1}
For any valuation profile $v$, and any single-value perturbation \(v'\) of \(v\), it holds that $\Aef\cap\Aefp\neq\varnothing $.
\end{restatable}

Choose an arbitrary good $h\in M$ and a designated recipient $r$, whose valuation of $h$ is updated.
We fix a picking order of agents where $r$ goes first.
Run a variation of the round-robin algorithm where agent $r$ is forced to pick $h$ in the first round, after which the algorithm proceeds as usual.
Since no agent but $r$ can pick $h$, all agents apart from possibly $r$ are \EFone.
Notice that our variation is equivalent to running round-robin to allocate $M\setminus \{h\}$ where agent $r$ is last in the picking order, after which $h$ is added to her bundle.
So, for agent $r$, allocations are also \EFone regardless of the value of $h$. Hence, the allocation is \EFone for all agents before and after the profile revision. 
For details, see 
Appendix~\ref{app:permutation-aware}.

However, this robust allocation can only be identified if the affected item is known in advance. In realistic settings, allocations are typically computed from pre-reported preferences, and agents may later revise their views of particular goods in ways that are not predictable beforehand. Without knowing which item changes, an allocation that was EF1 before a single-value perturbation may no longer remain such afterward (see Appendix~\ref{app:permutation-aware} for the proof). 

\begin{table*}[t]
\begin{center}
\begin{tabular}{@{}lllllllll@{}}
\toprule
                & $g_1$       & $g_2$       & $g_3$       & $g_4$       & $g_5$      & $\dots$      & $g_m$ \\
\midrule
agent $1\qquad$ & $P+3\qquad$ & $P$         & $P-1\qquad$ & $P-2\qquad$ & $3\quad$   & $\dots\quad$ & $3$   \\
agent $2$       & $2R$        & $3R-P\quad$ & $R$         & $2R$        & $1$        & $\dots$      & $1$   \\
\bottomrule
\end{tabular}
\end{center}
\caption{Valuation profile $v$ for agents $1$ and $2$.\label{fig:u}}
\label{fig:valuations}
\end{table*}

\begin{restatable}
    {proposition}{efonebutwithoutindentity}
\label{prop:ef1_but_without_identity}
There exists an instance with two agents and valuation profile $v$ such that, for every $A\in\Aef$, there exists a single-value perturbation $v'$ of $v$ for which $A\notin\Aefp$.
\end{restatable}

Moreover, as we show below, in settings where the updated item is unknown, repairing an \EFone allocation may, in the worst case, require reallocating a large fraction of the goods.


Indeed, \EFone can be highly fragile even under infinitesimal valuation updates. 
Consider the following simple example, which already shows linear-order repair distance.
Let $p \in \mathbb{N}$ and let there be $m=2p+4$ goods.
There are two \emph{distinguished} goods $g_1,g_2$ and $2p+2$ \emph{tail} goods.
Initially, Agent~$1$ receives the two distinguished goods, while Agent~$2$ receives all tail goods.  Agent~$1$ values the distinguished goods at $p+1$ and $p$, and every tail good at $1$.
Agent~$2$ values each distinguished good at $2p+2$, and every tail good at $1$.

The initial allocation is \EFone. Now, if the value of $g_1$ for Agent~$1$  decreases by an arbitrarily small amount, Agent~$1$'s \EFone constraint is violated.
Since Agent~$2$ initially has no distinguished good, moving even one tail good from Agent~$2$ to Agent~$1$ makes Agent~$2$ envious unless one of the distinguished goods is moved to Agent~$2$.
Thus, any repair must transfer a distinguished good to Agent~$2$ while moving tail goods to Agent~$1$.
After this transfer, Agent~$2$ has only one distinguished good, so Agent~$1$ can remove that good in her \EFone comparison and only consider the remaining tail.
The repair inequality is therefore essentially
\(
        p+\tau \ge (2p+2)-\tau,
\)
where $\tau$ is the number of tail goods moved to Agent~$1$.
Hence $\tau\ge (p+2)/2=m/4$.

This exercise is useful because the lower bound is almost immediate, and the construction easily extends to the $n$-agent case (see Theorem~\ref{thm:warmup-dummies} in Appendix~\ref{app:warmup-dummies}). It also reveals the limitation of this idea: once Agent~$2$ receives only one distinguished good, \EFone lets Agent~$1$ delete that very good from the comparison. To prove Theorem~\ref{thm:worst}, we therefore need a new construction that keeps a distinguished good in Agent~$2$’s repaired bundle even after one item is removed, which is what makes the stronger $\lfloor m/3\rfloor$ bound possible. 


Specifically, for every integer $m \ge 12$, we construct a two-agent additive instance with $m$ goods, for which there is an \EFone allocation $A$ for a valuation profile $v$ so that the following holds: for any $0<\varepsilon<1$ and a perturbed profile $v'$ which is obtained by decreasing the value of a single good for one agent by $\varepsilon$, such that the agent's ordinal ranking remains unchanged, we have that every \EFone allocation under $v'$ has allocation distance at least
\(
        \lfloor m/3\rfloor
\)
from $A$.  Moreover, this bound is tight for the constructed instance.

\smallskip
\noindent
\emph{Proof of Theorem~\ref{thm:worst}.}
Let
\[
\begin{gathered}
        t=\lfloor m/3\rfloor,
        \qquad
        P=m-4,
        \qquad
        R=m.
\end{gathered}
\]
Let 
\(
        D=\{g_1,g_2,g_3,g_4\}
\)
contain the \emph{distinguished goods}, and
\(
        T=\{g_5,\ldots,g_m\}
\)
the \emph{tail goods}.
The valuation profile $v$ is given in Table~\ref{fig:valuations}.
The valuation profile $v'$ is a single-value perturbation of $v$ where $v'_{1}(g_1)=v_{1}(g_1)-\varepsilon$.



The initial allocation is
\[
        A_1=\{g_1,g_3,g_4\},
        \qquad
        A_2=\Goods\setminus A_1=\{g_2\}\cup T .
\]

The initial \EFone constraint is tight, after removing $g_2$ from Agent~$2$'s bundle, while an infinitesimal decrease in the value of $g_1$ violates it. Indeed,
\[
        v_1(A_1)=(P+3)+(P-1)+(P-2)=3P,
\]
and
\[
        v_1(A_2\setminus\{g_2\})=v_1(T)=3P.
\]
However, after the update,
\[
        v'_1(A_1)=3P-\varepsilon,
\]
whereas removing $g_2$ from $A_2$ leaves the entire tail, of value $3P$.
Moreover, $g_2$ is Agent~$1$'s most valuable good in $A_2$, so this removal minimizes the value of the remainder. Removing any other item from $A_2$ does not eliminate Agent~$1$'s envy.

Agent~$2$ is also \EFone under $v$:
\[
        v_2(A_2)=(3R-P)+P=3R,
        \qquad
        v_2(A_1\setminus\{g_1\})=3R, 
\]
so the initial allocation $A$ is \EFone under $v$ but not under $v'$. 

Agent~$2$'s valuation prevents any repaired \EFone allocation from giving Agent~$1$ three of the four distinguished goods (see Lemma~\ref{lem:1} below). 
Once Agent~$1$ is limited to at most two distinguished goods, \EFone can only be restored by Agent~$1$ receiving about one third 
of the tail (Lemma~\ref{lem:2}). Both lemmas are proved in Appendix~\ref{app:ef1-computations}.

\begin{restatable}
{lemma}{lemmaone}
\label{lem:1}
In every \EFone allocation $B=(B_1,B_2)$ under $v'$, Agent~$1$ receives at most two goods from $D$.
\end{restatable}

\begin{restatable}
{lemma}{lemmatwo}
\label{lem:2}
Let $B=(B_1,B_2)$ be \EFone under $v'$.  
Then
\[
        \dist(A,B)\ge t.
\]
\end{restatable}

\noindent
It remains to show that the lower bound is tight for the constructed instance.
Let $H\subseteq T$ be any set of $t-1$ tail goods, and define
\[
        B^*_1=\{g_1,g_3\}\cup H,
        \qquad
        B^*_2=\Goods\setminus B^*_1.
\]
Compared with $A$, this allocation moves $g_4$ from Agent~$1$ to Agent~$2$ and
moves the $t-1$ goods of $H$ from Agent~$2$ to Agent~$1$.  
Therefore $\dist(A,B^*)=t$.

It is a straightforward calculation to check that $B^*$ is \EFone under $v'$. For details, see Appendix~\ref{app:ef1-computations}. \qed




\smallskip 
The following Proposition~\ref{prop:uniform-upper} shows an upper bound of $\lfloor m/2\rfloor$ on the repair cost of an \EFone allocation under arbitrary valuation perturbations. Closing the gap with the lower bound of Theorem~\ref{thm:worst} is an open question for future work.

\begin{proposition}
\label{prop:uniform-upper}
Let $\Goods$ be a set of $m$ goods and let $v=(v_1,v_2)$ be any two-agent additive valuation profile.
For any (not necessarily \EFone) starting allocation $A=(A_1,A_2)$ of $\Goods$, there exists an \EFone allocation $B$ under $v$ such that
\(
        \dist(A,B)\le \lfloor m/2\rfloor .
\)
\end{proposition}
\begin{proof}
By Johnston and Kazachkov~\citeyearpar{JohnstonKazachkov2024}, for every two-agent instance there is an allocation $\{X,Y\}$ such that both
\(
        B=(X,Y)
\)
and
\(
        \widetilde B=(Y,X)
\)
are \EFone under $v$.

For two agents, the allocation distance from $A$ to $B$ is
\(
        \dist(A,B)=|A_1\triangle X|,
\)
because $A_2=\Goods\setminus A_1$ and $Y=\Goods\setminus X$.
Similarly,
\(
        \dist(A,\widetilde B)=|A_1\triangle Y|.
\)
Each good is counted in exactly one of the two symmetric differences $A_1\triangle X$ and $A_1\triangle Y$, since $Y=\Goods\setminus X$.  
Therefore
\[
        \dist(A,B)+\dist(A,\widetilde B)
        =|A_1\triangle X|+|A_1\triangle Y|
        =m.
\]
At least one of the two \EFone orientations is therefore at a distance of at
most $m/2$ from $A$.  
Since the distance is an integer, it is at most $\lfloor m/2\rfloor$.
\end{proof}





\section{\EFone Subclasses}\label{sec:subclasses}


The fragility we identify in Section~\ref{sec:general} is not limited to \EFone alone: it carries on under stronger notions of fairness and efficiency, including \EFX and the subclass of \EFone allocations that are also f\PO.
In particular, we construct  an allocation that is both \EFone and f\PO whose repair cost after an infinitesimal perturbation is $\Omega(m)$ (Proposition~\ref{prop:ef1_po_n_agents}, proved in Appendix~\ref{app:EF1&fPO}), and likewise an \EFX allocation with repair distance  $\Omega(m)$ (Proposition~\ref{prop:efx_lower_bound}, proved in Appendix~\ref{app:EFX}).

\begin{restatable}{proposition}{efoneponagents}
\label{prop:ef1_po_n_agents}
For every \(n\geq 3\) and every \(m\geq 8\), there exist an \(n\)-agent, \(m\)-item instance with valuation profile \(v\), an infinitesimal perturbation \(v'\) of \(v\), and a utilitarian-welfare-maximizing (and hence fractionally Pareto-optimal and Pareto-optimal), \EFone allocation \(A\) under \(v\) such that 
\begin{align*}
    d(A,\Aefp)\geq \frac{m-1}{4}.
\end{align*}
\end{restatable}

\begin{restatable}{proposition}{efxlowerbound}
\label{prop:efx_lower_bound}
For every integer \(k\geq 4\), there exists a two-agent instance with $m=2k-1$
items, a valuation profile \(v\), an allocation \(A\) that is 
\EFX under \(v\), and an
infinitesimal perturbation \(v'\) of \(v\) such that
\[
d(A,\Aefp)
\geq
2\left\lceil\frac{k-4}{4}\right\rceil+1
=
\frac{m}{4}-O(1).
\]
\end{restatable}

Recall that the repair cost is defined with respect to restoring an \EFone allocation, which implies that attempting to reach an \EFone \& f\PO allocation (respectively, \EFX allocation) after a perturbation would come at a potentially even higher cost.

These lower bounds show that even structured fair allocations may require many item-owner changes after a tiny valuation update. This motivates a closer look at two canonical allocation rules that always produce EF1 outcomes: maximum Nash welfare (MNW) and round-robin (RR).

\subsection{Maximum Nash Welfare}\label{subsec:MNW}
Here we prove Theorem~\ref{thm:MNW}, which is our first positive result showing the repair cost of $1$ for \MNW allocations under infinitesimal perturbations. 
We first prove a stronger upper bound, valid for any number of agents, in Proposition~\ref{lem:mnw_upper_bound}, and then match it with a lower bound in Proposition~\ref{lem:mnw_lower_bound}. 

\begin{restatable}
    {proposition}{mnwoneitemupperbound}
\label{lem:mnw_upper_bound}
Consider any instance with $n \geq 2$ agents, $m \geq n$ items, and strictly positive valuations. Let \(A\) be a
Nash-welfare-maximizing allocation under \(v\). If \(v'\) is an infinitesimal
perturbation of \(v\), 
then
\[
d(A,\Aefp)\leq 1.
\]
\end{restatable}




The proof has two main steps. First, since any Nash-welfare-maximizing allocation is \EFone, we prove that if agent \(p\)'s \EFone inequality toward agent \(q\) is tight, then moving any item from \(q\) to \(p\) preserves the Nash product. So such a transfer gives another Nash-welfare maximizer.

Second, we check what happens under an infinitesimal perturbation of one agent-item value. If the value decreases and the changed item is not in the perturbed agent’s bundle, or if the value increases and the changed item is in that bundle, the original allocation stays \EFone.

There remain two potentially problematic cases.
If the value of an item in the perturbed agent’s bundle decreases, then either all of that agent’s \EFone inequalities remain strict and nothing changes, or at least one inequality is tight; in the latter case, the proof moves any item from the agent causing the tightness to the perturbed agent.

If instead the value of an item in another agent’s bundle increases, then only the comparison with that bundle can fail; if it does, the corresponding inequality is tight, and the proof moves the changed item itself to the perturbed agent.

By the first step, the resulting allocation is still Nash-welfare maximizing under the original profile and hence is \EFone under that profile. We then verify that the perturbed agent also remains \EFone under the perturbed profile: in the increasing case, the perturbation increases the value of her new bundle, while in the decreasing case, infinitesimality ensures that the transferred item  compensates for the decrease.

Thus the repaired allocation is \EFone under the perturbed profile and differs from the original allocation by at most one item. For the detailed proof, see Appendix~\ref{app:MNW}.

Notably, our proof shows that the \EFone allocation produced by the procedure is also \MNW with respect to the original valuation profile \(v\). However, it need not be \MNW with respect to the perturbed profile \(v'\). In fact, obtaining an \MNW allocation under \(v'\) from the initial allocation may require moving all \(m\) items (see Proposition~\ref{prop:mnw_to_mnw} in Appendix~\ref{app:MNW}).



\begin{restatable}
    {proposition}{mnwlowerbound}
\label{lem:mnw_lower_bound}
For every \(n\geq 3\) and every \(m\geq n+1\), there exists an \(n\)-agent
\(m\)-item instance with strictly positive valuation profile $v$,
a Nash-welfare-maximizing allocation \(A\) under \(v\), and an infinitesimal perturbation $v'$ of $v$ such that
\[
d(A,\Aefp)=1.
\]
\end{restatable}

The proof builds an instance where a Nash-welfare-maximizing allocation is \EFone is tight at the equality, that an infinitesimal decrease in one value destroys \EFone, but only by one item. For a detailed construction, see Appendix~\ref{app:MNW}.

The restriction \(m\geq n+1\) is natural for an exact lower bound of one.
If \(m=n\), then every Nash-welfare-maximizing allocation has positive Nash
product and therefore gives exactly one item to every agent.  Removing the
only item from any envied bundle leaves the empty bundle, so an
infinitesimal decrease cannot destroy \EFone; the required distance is then zero.

The guarantee of Theorem~\ref{thm:MNW} depends critically on the perturbation being infinitesimal. If the value change is allowed to be arbitrary but still affects only one agent-item pair, then an \MNW allocation may require moving as many as $m/2$ items to restore \EFone, and this lower bound already appears for bivalued valuations (see Example~\ref{exp:Bivalued-preferences} in Section~\ref{sec:special}). For general additive valuations, Proposition~\ref{prop:efx_mnw_large_perturbations} (proved in Appendix~\ref{app:arbitraryMNW&EFX}) shows that \emph{every} \MNW or \EFX allocation has an $\Omega(m)$ repair distance. 

\begin{restatable}{proposition}{efxmnwlargeperturbations}
\label{prop:efx_mnw_large_perturbations}
For every integer \(k\geq 2\), there exists a two-agent 
instance with \(m=2k+1\) items, a valuation profile \(v\), and a single-value
perturbation \(v'\) such that
\begin{align*}
\min_{A\in\mathcal{A}_{\text{\EFX}}}d(A,\Aefp)
&=
\frac{m-3}{2}, \text{ and}\\
\min_{A\in\mathcal{A}_{\text{MNW}}}d(A,\Aefp)
&=
\frac{m-1}{2},   
\end{align*}
where \(\mathcal{A}_{\text{\EFX}}\) and \(\mathcal{A}_{\text{MNW}}\) denote,
respectively, the sets of \EFX and Nash-welfare-maximizing allocations under
\(v\).
\end{restatable}

\subsection{Round-Robin}\label{subsec:RR} Here we prove our second positive result (Theorem~\ref{thm:RR}). Specifically, we utilize the results of Mutzari, Aumann, and Kraus~\citeyearpar{MutzariAumannKraus2023} to prove the $O(n)$ bound on the cost of repair of an \RR allocation for every instance and every single-value perturbation (see Proposition~\ref{prop:roundrobin-known}), and then show it is asymptotically tight even for infinitesimal perturbations (Proposition~\ref{prop:rr_linear_lower_bound}). 

For the round-robin algorithm, only each agent’s tie-broken ranking among individual items matters. If a perturbation leaves an agent's rankings unchanged, then the round-robin outcome is unchanged as well. More generally, an ordinal change can be described as a sequence of \emph{adjacent swaps} in the tie-broken ranking: if two goods $x$ and $y$ are consecutive in an agent’s ranking, then an adjacent swap reverses their order in the revised profile while leaving all other pairwise comparisons unchanged.

\begin{proposition}[Upper bound for round-robin]
\label{prop:roundrobin-known}
Let $A$ be a round-robin allocation for a valuation profile $v$.  
Suppose that $v'$ is obtained from $v$ by $K$ adjacent swaps, possibly involving several
agents and possibly applying several swaps to the same agent.  
Then $d(A,\Aefp)= O(n K)$.
\end{proposition}
\begin{proof}
We will use a result by Mutzari, Aumann, and Kraus~\citeyearpar{MutzariAumannKraus2023} who consider a setting where items are dynamically removed and added to an instance. We prove this claim by combining the deletion and addition cases.
Let $G_{\Delta}= \{g \in M\ |\ \exists i \in N : v_{i}(g)\not= v_{i}'(g)\}$ be the set of goods whose value changes.  
Since each adjacent swap affects at most two goods, $|G_{\Delta}|\le 2K$.  
Remove from agents all goods in $G_\Delta$ together with all goods allocated in the same rounds as the rounds in which $G_{\Delta}$ were allocated.
The new allocation remains a round-robin allocation, albeit under a reduced set of goods, and the total number of removed goods is at most $n|G_\Delta|$.
We then reassign each removed good with their $v'$ values, by running the round-robin algorithm on all $n|G_\Delta|$ removed goods with the picking-order reversed. 
\citet{MutzariAumannKraus2023} prove that reassigning the items in this way will result in an \EFone allocation.
Hence at most $O(n|G_{\Delta}|)$ goods may change owner and $d(A,\Aefp)=O(nK)$.
\end{proof}

For tightness, we assume that when agents choose items in round-robin, they break ties in favor of lower-indexed items.

\begin{restatable}[Linear lower bound for round-robin]
{proposition}{rrlinearlowerbound}
\label{prop:rr_linear_lower_bound}
For every \(n\geq 3\), there exists an \(n\)-agent  $m$-item
instance with 
a valuation profile $v$, a
round-robin allocation \(A\), and an infinitesimal perturbation \(v'\)
such that
\[
d(A,\Aefp)=n-1.
\]
\end{restatable}

The proof builds a round-robin instance in which every agent $j$ has a ``private'' set of goods that round-robin gives to her, but neighboring agents also value overlapping prefixes of those bundles. This structure makes the initial allocation $A$ \EFone, yet very fragile: after an infinitesimal decrease in agent $n$’s value for one good, $A$ is no longer \EFone.

The lower bound of $n-1$ is proved by a backward-induction argument. For each $j$, we define a set $C_j$ of goods in $A_j$ that agent $j+1$ values. We then show that in any \EFone repair $B$, agent $j$ cannot keep all of $C_j$. The base case uses agent $n$: if $B_{n-1}$ keeps all goods in $C_{n-1}$, then agent $n$ would envy $B_{n-1}$ even after deleting one good. The induction step propagates this obstruction backward from agent $n-1$ to agent $1$, forcing at least one good to leave each of the first $n-1$ bundles, so at least $n-1$ goods must change owner.

The proof then matches this lower bound with an explicit repair: cyclically shift the first-round goods among agents $\{1,\ldots,n-1\}$. This changes exactly $n-1$ goods and restores \EFone. So, the repair distance is exactly $n-1$, which gives the $\Omega(n)$ lower bound for round-robin allocations. See Appendix~\ref{app:RR} for the full proof. 

Note that the \EFone allocation produced by the procedure need not be \RR with respect to the perturbed profile \(v'\). In fact, obtaining an \RR allocation under \(v'\) from the initial \RR allocation may require moving all \(m\) items (see Proposition~\ref{prop:rr-three-agents} in Appendix~\ref{app:RR2RR}).



\section{Special Cases of Additive Valuations}\label{sec:special}

In this section, we consider two special cases 
of additive valuation functions, for which we prove Theorem~\ref{thm:special}. Specifically, 
for bivalued valuations~\cite{AZIZ2019}, we establish a lower bound on the cost of repair  that asymptotically matches the universal upper bound for general \EFone allocations (see Example~\ref{exp:Bivalued-preferences}).  
We also study lexicographic valuations, for which we show that the repair distance is bounded by the number of agents, $n$ (Proposition~\ref{prop:lexicographic}).


\begin{definition}[Bivalued preferences]
A valuation profile $v$ is bivalued if there exist two numbers $\alpha>\beta\geq 0$ such that, for every good $g\in\Goods$ and every agent $i\in \Agents$ , $v_i(g)\in\{\alpha,\beta\}$.
\end{definition}

In this domain, it is natural to consider a perturbation notion where an agent's value for an item changes from $\alpha$ to $\beta$. Using methods similar to those in Section~\ref{sec:general}, we show that \EFone remains highly sensitive to such perturbations, when agents have bivalued preferences.

\begin{example}\label{exp:Bivalued-preferences}
Consider two agents and $m\geq4$ goods: one \emph{distinguished} good $g_1$ and $m-1$ \emph{tail} goods $g_2,g_3,\ldots,g_m$.  
Under the initial profile $v$, $v_1(g_1)=\alpha=m$ while $v_1(g_i)=\beta=1$ for $i>1$ and $v_2(g_j)=1$ for all $j\in \Goods$.  
In the initial allocation $A$, agent~$1$ receives the distinguished good and agent~$2$ receives all the tail goods; $A$ is \EFone, \EFX and \MNW under $v$.  
If $v'$ differs from $v$ only in $v'_1(g_1)=\beta=1$, then $A$ is no longer \EFone.  
Since agent~$2$ has no distinguished goods, only tail goods can be moved from agent~$2$'s bundle to agent~$1$'s.  
Restoring \EFone therefore requires at least $\lfloor m/2-1\rfloor$ tail goods to move. Since all goods have a value of 1 for both agents the resulting allocation is also \EFX and \MNW.
\end{example}


For the class of lexicographic valuations, we provide a strong positive result, which holds under a very general notion of perturbations, namely ones where valuations of all agents may simultaneously shift to any new preference profile that is lexicographic.  

\begin{definition}[Lexicographic valuations]
An additive valuation $v_i$ is lexicographic if there is a strict ranking $\succ_i$ of the goods such that, for every good $g$,
\(
    v_i(g) > \sum_{h \prec_i g} v_i(h),
\)
where $h \prec_i g$ means that $i$ ranks $g$ above $h$.
A valuation profile is lexicographic if every agent's valuation is lexicographic.
\end{definition}

Given an initial allocation $A=(A_1,\ldots,A_n)$ and a lexicographic valuation
profile $v$, define the following \emph{one-pass repair procedure}. Fix an arbitrary order of the agents. Starting with a full set of goods, visit the agents once in this order.  
Whenever an agent is visited, give her the highest-ranked among the remaining goods.  
After a single pass, return any unchosen good to its owner in the original allocation $A$.

\begin{proposition}\label{prop:lexicographic}
Let $A$ be any allocation of $m$ goods among $n$ agents, and let $v$ be a
lexicographic valuation profile.  
The allocation $B$ returned by the one-pass repair procedure is \EFone under $v$.  
Moreover,
\(
    \dist(A,B) \le \min\{n,m\}.
\)
More generally, if an implemented allocation is followed by a valuation update whose revised profile is lexicographic, then an \EFone repair exists after moving at most $\min\{n,m\}$ goods.
\end{proposition}

\begin{proof}
Let $G_{\text{sel}}$ be the set of goods selected during the one-pass repair 
procedure.  
Every good outside $G_{\text{sel}}$ is returned to its owner in the original allocation $A$.  
Thus, only goods in $G_{\text{sel}}$ can change owner, and so
\(
    \dist(A,B) \le |G_{\text{sel}}| \le \min\{n,m\}.
\)

It remains to prove that $B$ is \EFone.  
Fix two distinct agents $i$ and $j$.
First suppose that agent $i$ selected a good in the one-pass phase; call it
$p_i$.  
We claim that $B_j$ contains at most one good that agent $i$ ranks above $p_i$.

Indeed, any unselected good was still available when agent $i$ chose $p_i$.
Since $p_i$ was agent $i$'s highest-ranked available good at that time, no unselected good can be ranked above $p_i$ by agent $i$.  
Therefore, every good in $B_j$ that agent $i$ ranks above $p_i$ must have been selected during the one-pass procedure.  
But each agent receives at most one selected good in that phase, so $B_j$ contains at most one such good.

If $B_j=\emptyset$, \EFone is immediate.
If $B_j$ contains a good $h$ that agent $i$ ranks above $p_i$, remove this good.
If it contains no such good and $B_j$ is non-empty, remove an arbitrary good $h \in B_j$.  
In either case, every good in $B_j\setminus\{h\}$ is ranked below $p_i$ by agent $i$.  
By lexicographic dominance,
\[
    v_i(p_i) > \sum_{g \prec_i p_i} v_i(g)
        \ge v_i(B_j\setminus\{h\}).
\]
Since $p_i \in B_i$, we have $v_i(B_i) \ge v_i(p_i)$, and hence
\(
    v_i(B_i) > v_i(B_j\setminus\{h\}).
\)
Thus, agent $i$ is \EFone towards agent $j$.

If agent $i$ did not select a good, then all the goods were exhausted before her turn.  
In this case, each non-empty bundle in $B$ consists of a single selected good.  
Hence, after deleting that good from any other agent's bundle, agent $i$ compares her own bundle with the empty bundle and is \EFone. So, every agent is \EFone towards every other agent, and $B$ is \EFone.
\end{proof}

\section{Conclusion}\label{sec:conclusion}
This paper studied the fragility of \EFone allocations under single-value perturbations of additive valuations. Our main message is that \EFone can be surprisingly brittle: even an arbitrarily small change in one agent’s value for one item can force substantial reallocation when the affected item is not known in advance. In the worst case, restoring \EFone may require moving a linear number of goods, and for two agents we gave a $\lfloor m/3\rfloor$ lower bound.

At the same time, the paper identifies a clear hierarchy of robustness among common allocation rules. Maximum Nash welfare allocations are exceptionally stable under infinitesimal perturbations, with repair cost is at most 1, while round-robin allocations exhibit a different kind of sensitivity, with repair cost growing linearly in the number of agents rather than the number of goods. These two rules therefore provide contrasting examples of how algorithmic structure influences post-allocation robustness.

We also showed that fragility persists under stronger fairness and efficiency requirements, such as \EFX and \EFone combined with fractional Pareto optimality.
This suggests that the phenomenon is not an artifact of \EFone alone, but a broader feature of fairness under changing preferences. On the positive side, lexicographic preferences admit low-recourse repair, showing that domain structure can substantially reduce instability.

Several directions remain open. First, it would be valuable to tighten the remaining upper and lower bounds for general additive valuations.
Second, it would be interesting to design efficient repair algorithms that are not tied to a specific initial allocation rule, but instead find near-minimal \EFone repairs from an arbitrary implemented allocation.
Third, the special case of bivalued preferences suggests further questions about how the repair cost changes when the two values become closer, or when perturbations are restricted to preserving approximate structure.
Finally, extending this recourse perspective to other fairness notions, including maximin-share fairness and related relaxations, seems like a promising direction for future work.

Overall, our results show that robustness is an important and highly nontrivial dimension of fair division: allocations that are fair ex ante may differ sharply in how well they tolerate even tiny changes in the underlying valuations.

\bibliography{aaai2027}

@inproceedings{LiptonMarkakisMosselSaberi2004,
  author    = {Lipton, Richard J. and Markakis, Evangelos and Mossel, Elchanan and Saberi, Amin},
  title     = {On Approximately Fair Allocations of Indivisible Goods},
  booktitle = {Proceedings of the 5th ACM Conference on Electronic Commerce (EC)},
  pages     = {125--131},
  publisher = {ACM},
  year      = {2004},
  doi       = {10.1145/988772.988792},
  url       = {https://doi.org/10.1145/988772.988792}
}

@article{Budish2011,
  author  = {Budish, Eric},
  title   = {The Combinatorial Assignment Problem: Approximate Competitive Equilibrium from Equal Incomes},
  journal = {Journal of Political Economy},
  volume  = {119},
  number  = {6},
  pages   = {1061--1103},
  year    = {2011},
  doi     = {10.1086/664613},
  url     = {https://doi.org/10.1086/664613}
}

@inproceedings{dupuis2009,
  author    = {Dupuis-Roy, Nicolas and Gosselin, Fr{\'e}d{\'e}ric},
  title     = {An Empirical Evaluation of Fair-Division Algorithms},
  booktitle = {Proceedings of the Annual Meeting of the Cognitive Science Society},
  volume    = {31},
  pages     = {2681--2686},
  year      = {2009},
  url       = {https://www.mapageweb.umontreal.ca/gosselif/CogSci09final.pdf}
}

@article{AmanatidisEtAl2023Survey,
  author  = {Amanatidis, Georgios and Aziz, Haris and Birmpas, Georgios and Filos-Ratsikas, Aris and Li, Bo and Moulin, Herv{\'e} and Voudouris, Alexandros A. and Wu, Xiaowei},
  title   = {Fair Division of Indivisible Goods: Recent Progress and Open Questions},
  journal = {Artificial Intelligence},
  volume  = {322},
  pages   = {103965},
  year    = {2023},
  doi     = {10.1016/j.artint.2023.103965},
  url     = {https://doi.org/10.1016/j.artint.2023.103965}
}

@article{AzizLiMoulinWu2022,
  author  = {Aziz, Haris and Li, Bo and Moulin, Herv{\'e} and Wu, Xiaowei},
  title   = {Algorithmic Fair Allocation of Indivisible Items: A Survey and New Questions},
  journal = {ACM SIGecom Exchanges},
  volume  = {20},
  number  = {1},
  pages   = {24--40},
  year    = {2022},
  doi     = {10.1145/3572885.3572887},
  url     = {https://doi.org/10.1145/3572885.3572887}
}

@inproceedings{AleksandrovWalsh2020,
  author    = {Aleksandrov, Martin and Walsh, Toby},
  title     = {Online Fair Division: A Survey},
  booktitle = {Proceedings of the 34th AAAI Conference on Artificial Intelligence (AAAI)},
  pages     = {13557--13562},
  publisher = {AAAI Press},
  year      = {2020},
  doi       = {10.1609/aaai.v34i09.7081},
  url       = {https://doi.org/10.1609/aaai.v34i09.7081}
}

@inproceedings{HeProcacciaPsomasZeng2019,
  author    = {He, Jiafan and Procaccia, Ariel D. and Psomas, Alexandros and Zeng, David},
  title     = {Achieving a Fairer Future by Changing the Past},
  booktitle = {Proceedings of the 28th International Joint Conference on Artificial Intelligence (IJCAI)},
  pages     = {343--349},
  publisher = {International Joint Conferences on Artificial Intelligence Organization},
  year      = {2019},
  doi       = {10.24963/ijcai.2019/49},
  url       = {https://doi.org/10.24963/ijcai.2019/49}
}

@inproceedings{CooksonEbadianShah2025,
  author    = {Cookson, Benjamin and Ebadian, Soroush and Shah, Nisarg},
  title     = {Temporal Fair Division},
  booktitle = {Proceedings of the 39th AAAI Conference on Artificial Intelligence (AAAI)},
  pages     = {13727--13734},
  publisher = {AAAI Press},
  year      = {2025},
  doi       = {10.1609/aaai.v39i13.33500},
  url       = {https://doi.org/10.1609/aaai.v39i13.33500}
}

@inproceedings{ElkindLamLatifianNeohTeh2025,
  author    = {Elkind, Edith and Lam, Alexander and Latifian, Mohamad and Neoh, Tzeh Yuan and Teh, Nicholas},
  title     = {Temporal Fair Division of Indivisible Items},
  booktitle = {Proceedings of the 24th International Conference on Autonomous Agents and Multiagent Systems (AAMAS)},
  pages     = {676--685},
  publisher = {IFAAMAS},
  year      = {2025},
  doi       = {10.5555/3709347.3743584},
  url       = {https://www.ifaamas.org/Proceedings/aamas2025/pdfs/p676.pdf}
}

@inproceedings{MutzariAumannKraus2023,
  author    = {Mutzari, Dolev and Aumann, Yonatan and Kraus, Sarit},
  title     = {Resilient Fair Allocation of Indivisible Goods},
  booktitle = {Proceedings of the 22nd International Conference on Autonomous Agents and Multiagent Systems (AAMAS)},
  pages     = {2688--2690},
  publisher = {IFAAMAS},
  year      = {2023},
  doi       = {10.5555/3545946.3599044},
  url       = {https://www.ifaamas.org/Proceedings/aamas2023/pdfs/p2688.pdf}
}

@inproceedings{ChandramouleeswaranNimbhorkarRathi2025,
  author    = {Chandramouleeswaran, Harish and Nimbhorkar, Prajakta and Rathi, Nidhi},
  title     = {Fair Division in a Variable Setting},
  booktitle = {Proceedings of the 24th International Conference on Autonomous Agents and Multiagent Systems (AAMAS)},
  pages     = {472--480},
  publisher = {IFAAMAS},
  year      = {2025},
  doi       = {10.5555/3709347.3743562},
  url       = {https://www.ifaamas.org/Proceedings/aamas2025/pdfs/p472.pdf}
}

@article{IgarashiKamiyamaSuksompongYuen2024,
  author  = {Igarashi, Ayumi and Kamiyama, Naoyuki and Suksompong, Warut and Yuen, Sheung Man},
  title   = {Reachability of Fair Allocations via Sequential Exchanges},
  journal = {Algorithmica},
  volume  = {86},
  number  = {12},
  pages   = {3653--3683},
  year    = {2024},
  doi     = {10.1007/s00453-024-01271-y},
  url     = {https://doi.org/10.1007/s00453-024-01271-y}
}

@inproceedings{YuenIgarashiKamiyamaSuksompong2025,
  author    = {Yuen, Sheung Man and Igarashi, Ayumi and Kamiyama, Naoyuki and Suksompong, Warut},
  title     = {Reforming an Unfair Allocation by Exchanging Goods},
  booktitle = {Proceedings of the 36th International Symposium on Algorithms and Computation (ISAAC)},
  series    = {Leibniz International Proceedings in Informatics},
  volume    = {359},
  pages     = {54:1--54:21},
  publisher = {Schloss Dagstuhl -- Leibniz-Zentrum f{\"u}r Informatik},
  year      = {2025},
  doi       = {10.4230/LIPIcs.ISAAC.2025.54},
  url       = {https://doi.org/10.4230/LIPIcs.ISAAC.2025.54}
}

@inproceedings{LiBeiYan2022,
  author    = {Li, Zihao and Bei, Xiaohui and Yan, Zhenzhen},
  title     = {Proportional Allocation of Indivisible Resources under Ordinal and Uncertain Preferences},
  booktitle = {Proceedings of the 38th Conference on Uncertainty in Artificial Intelligence (UAI)},
  series    = {Proceedings of Machine Learning Research},
  volume    = {180},
  pages     = {1148--1157},
  publisher = {PMLR},
  year      = {2022},
  url       = {https://proceedings.mlr.press/v180/li22d.html}
}

@inproceedings{MurrayKroerPeysakhovichShah2020,
  author    = {Murray, Riley and Kroer, Christian and Peysakhovich, Alex and Shah, Parikshit},
  title     = {Robust Market Equilibria with Uncertain Preferences},
  booktitle = {Proceedings of the 34th AAAI Conference on Artificial Intelligence (AAAI)},
  pages     = {2192--2199},
  publisher = {AAAI Press},
  year      = {2020},
  doi       = {10.1609/aaai.v34i02.5595},
  url       = {https://doi.org/10.1609/aaai.v34i02.5595}
}

@misc{DangHalpernMakurPsomasSinghVerma2026,
    title={Fair Division Under Inaccurate Preferences}, 
    author={Trung Dang and Daniel Halpern and Anuran Makur and Alexandros Psomas and Japneet Singh and Paritosh Verma},
    year={2026},
    eprint={2602.24169},
    archivePrefix={arXiv},
    primaryClass={cs.GT},
    url={https://arxiv.org/abs/2602.24169}, 
}

@misc{JohnstonKazachkov2024,
    title={Symmetrically Fair Allocations of Indivisible Goods}, 
    author={Connor Johnston and Aleksandr M. Kazachkov},
    year={2024},
    eprint={2406.13824},
    archivePrefix={arXiv},
    primaryClass={cs.GT},
    url={https://arxiv.org/abs/2406.13824}, 
}

@inproceedings{GourvesLescaWilczynski2021,
  author    = {Gourv{\`e}s, Laurent and Lesca, Julien and Wilczy{\'n}ski, Ana{\"e}lle},
  title     = {On Fairness via Picking Sequences in Allocation of Indivisible Goods},
  booktitle = {Algorithmic Decision Theory},
  series    = {Lecture Notes in Computer Science},
  volume    = {13023},
  pages     = {258--272},
  publisher = {Springer},
  year      = {2021},
  doi       = {10.1007/978-3-030-87756-9_17},
  url       = {https://doi.org/10.1007/978-3-030-87756-9_17}
}

@article{AZIZ2019,
title = {Efficient reallocation under additive and responsive preferences},
journal = {Theoretical Computer Science},
volume = {790},
pages = {1-15},
year = {2019},
issn = {0304-3975},
doi = {https://doi.org/10.1016/j.tcs.2019.05.011},
url = {https://www.sciencedirect.com/science/article/pii/S0304397519303196},
author = {Haris Aziz and Péter Biró and Jérôme Lang and Julien Lesca and Jérôme Monnot}
}

@article{CaragiannisEtAl2019,
author  = {Caragiannis, Ioannis and Kurokawa, David and Moulin, Herv{\'e} and Procaccia, Ariel D. and Shah, Nisarg and Wang, Junxing},
title   = {The Unreasonable Fairness of Maximum {Nash} Welfare},
journal = {ACM Transactions on Economics and Computation},
volume  = {7},
number  = {3},
pages   = {12:1--12:32},
year    = {2019},
doi     = {10.1145/3355902},
url     = {https://doi.org/10.1145/3355902}
}

\appendix

\section{Perturbation-Aware Allocations}\label{app:permutation-aware}


\propbestefone*

\begin{proof}
Fix a non-negative additive valuation profile $v$, and a single-value perturbation $v'$ of $v$ in which  good $h\in\Goods$ changes value.
Fix an arbitrary designated agent $r$. Allocate the items in $\Goods\setminus\{h\}$ using the round-robin procedure analyzed in Section~\ref{sec:preliminaries}, with a fixed ordering of the agents in which $r$ appears last. Let $C=(C_1,\ldots,C_n)$ denote the resulting allocation.
Set
\[
        A_r=C_r\cup\{h\},
        \qquad
        A_j=C_j\quad(j\ne r).
\]
The round-robin allocation $C$ is \EFone.  Moreover, since every agent $j\ne r$
precedes $r$ in the picking order, comparing their picks round by round gives
\[
        v_j(C_j)\ge v_j(C_r).
\]

For the designated agent $r$, non-negativity and the \EFone inequalities of $C$
give, for every other agent  $j\ne r$,
\[
\begin{aligned}
        v'_r(A_r)
        &=v_r(C_r)+v'_r(h)\\
        &\ge v_r(C_r)\\
        &\ge v_r(C_j)-\max_{g\in C_j}v_r(g)\\
        &=v'_r(A_j)-\max_{g\in A_j}v'_r(g)
\end{aligned}
\]
since $A_j = C_j$. Thus, agent $r$ is \EFone.  For an agent $j\ne r$, all comparisons with
bundles other than $A_r$ are unchanged from $C$, while removing $h$ from
$A_r$ gives
\[
        v'_j(A_j)=v_j(C_j)\ge v_j(C_r)=v'_j(A_r\setminus\{h\}).
\]
The same inequality holds for $v_j$.
Hence every agent is \EFone under both $v$ and $v'$.
\end{proof}

Notably, this argument shows that, if the item whose value may change is known in advance, one can construct an EF1 allocation that remains EF1 after the perturbation. The following proposition, however, shows that some prior information about the perturbation is necessary for such construction.


\efonebutwithoutindentity*

\begin{proof}
Let $M=\{a,b,c\}$,
and let both agents value every item at \(1\). That is,
$v_i(g)=1$ for every $i\in\{1,2\}$ and $g\in M$.

Let \(A=(A_1,A_2)\) be any EF1 allocation under this profile. Neither agent
can receive all three items, because an agent with an empty bundle would still
envy the other agent after the removal of any one item. Therefore, the bundle
sizes in every EF1 allocation are \(1\) and \(2\).

Let \(i\) be the agent who receives a single item $h$.
Let \(v'\) be a single-value perturbation of $v$ affecting \((i,h)\) where $v'_i(h)=1-\varepsilon$ for any $0<\varepsilon<1$.

Allocation $A$ is not \EFone under the perturbed valuation profile since, for the other agent $j \neq i$ and any item $g \in A_j$,
\begin{align*}
v'_i(A_i)=1-\varepsilon < 1 = v'_i(A_j \setminus \{g\}).
\end{align*}
This completes the proof.
\end{proof}

\section{Lower Bound for $n$ Agents}\label{app:warmup-dummies}
\begin{theorem}
\label{thm:warmup-dummies}
There is an $n$-agent additive instance with $m$ goods, an \EFone allocation $A$, and a infinitesimal perturbation such that the repair cost is at least
\[
        1+\left\lceil \frac{m-2}{4}\right\rceil
\]
For the constructed instance this bound is tight.
\end{theorem}

\begin{proof}
Let $0<\varepsilon<1$, $n\ge 3$, and $m\ge 8$ be even. Write
\[
        m=2p+4,
        \qquad
        q=2p+2=m-2.
\]
Let $D=\{g_1,g_2\}$ be the two distinguished goods and let $T=\{g_3,\ldots,g_m\}$ be the set of tail goods.  
Thus $|T|=q$.  Agents~$1$ and~$2$ have the following valuations:
\[
\begin{array}{lll}
        v_1(g_1)=p+1, & v_1(g_2)=p, & v_1(g)=1 \quad(g\in T), \\
        v_2(g_1)=q,   & v_2(g_2)=q, & v_2(g)=1 \quad(g\in T).
\end{array}
\]
Fix one tail good $h\in T$.  
Each dummy agent $i\in\{3,\ldots,n\}$ values $h$ at $1$ and every other good at $0$.

The initial allocation is
\[
        A_1=D,
        \qquad
        A_2=T,
        \qquad
        A_i=\varnothing \quad(i\ge 3).
\]
It is \EFone.


Agent~$1$ is tight because, for every $g\in T$,
\[
        v_1(A_1)=2p+1=v_1(A_2\setminus\{g\}).
\]
Agent~$2$ is tight because
\[
        v_2(A_2)=q
        =v_2(A_1\setminus\{g_1\})
        =v_2(A_1\setminus\{g_2\}).
\]
Each dummy agent values only the tail good $h$.
After deleting $h$ from the bundle containing it, a dummy agent values that bundle at $0$ and already values every other bundle at $0$.
The remaining comparisons are with empty bundles.
Hence all agents satisfy \EFone.

Define $v'$ by changing only
\(
        v'_1(g_1)=p+1-\varepsilon.
\)
All other values remain unchanged.
For $0<\varepsilon<1$, we have $p+1-\varepsilon>p>1$, so Agent~$1$'s ordinal ranking is unchanged.
The allocation $A$ is no longer \EFone under $v'$ because
\[
        v'_1(A_1)=2p+1-\varepsilon<2p+1=v'_1(A_2\setminus\{g\})
        \qquad(g\in T).
\]

Now let $B$ be an arbitrary \EFone allocation under $v'$. 
Let
\[
        \lambda=|B_1\cap D|,
        \qquad
        \tau=|B_1\cap T|,
\]
and let $\sigma$ be the number of tail goods allocated to dummy agents.  
Since all distinguished goods initially belong to Agent~$1$ and all tail goods initially belong to Agent~$2$, we have
\begin{equation}
        \dist(A,B)=(2-\lambda)+\tau+\sigma.
        \label{eq:dummy-distance}
\end{equation}
We first show that $\lambda\le 1$.  Suppose $\lambda=2$.  
Then Agent~$2$ owns no distinguished good and owns exactly $q-\tau-\sigma$ tail goods.  Agent~$2$'s \EFone condition towards Agent~$1$ gives
\[
        q-\tau-\sigma
        \ge
        (2q+\tau)-q
        =q+\tau.
\]
Thus $\tau=\sigma=0$.  
But then $B=A$, which is not \EFone under $v'$.  
Hence $\lambda\le 1$.

Agent~$1$'s value for her own bundle is at most
\[
        v'_1(B_1)\le p+1-\varepsilon+\tau.
\]
Agent~$2$ owns $q-\tau-\sigma$ tail goods.  
After removing one good from $B_2$, Agent~$1$ values the remainder at least $q-\tau-\sigma-1$: if $B_2$ contains a distinguished good, deleting one good leaves all these tail goods; if $B_2$ contains only tail goods, deleting one tail good leaves $q-\tau-\sigma-1$ of them.  
Therefore Agent~$1$'s \EFone condition towards Agent~$2$ implies
\(
        p+1-\varepsilon+\tau
        \ge
        q-\tau-\sigma-1.
\)
Since $q=2p+2$, this gives
\(
        2\tau+\sigma\ge p+\varepsilon.
\)
The left-hand side is an integer and $\varepsilon>0$, so
\(
        2\tau+\sigma\ge p+1.
\)

Consequently
\(
        \tau+\sigma\ge \left\lceil \frac{p+1}{2}\right\rceil.
\)
Together with $\lambda\le 1$ and \eqref{eq:dummy-distance}, this proves
\[
        \dist(A,B)
        \ge
        1+\left\lceil \frac{p+1}{2}\right\rceil
        =
        1+\left\lceil \frac{m-2}{4}\right\rceil.
\]

Finally, the bound is attained.  
Let $H\subseteq T$ have size
\(
        |H|=\left\lceil \frac{p+1}{2}\right\rceil,
\)
and define
\[
\begin{aligned}
        B^*_1&=\{g_1\}\cup H,
        & B^*_2&=T\setminus H,\\
        B^*_3&=\{g_2\},
        & B^*_i&=\varnothing \quad(i\ge 4).
\end{aligned}
\]
This allocation moves $g_2$ to a dummy agent and moves the goods of $H$ from Agent~$2$ to Agent~$1$, so its distance from $A$ is exactly $1+\lceil(p+1)/2\rceil$.
$B^*$ is \EFone under $v'$. 

For Agent~$1$ and any $g\in B^*_2$,
\[
\begin{aligned}
        v'_1(B^*_1)
        &=p+1-\varepsilon+|H|\\
        &\ge q-|H|-1\\
        &=v'_1(B^*_2\setminus\{g\}),
\end{aligned}
\]
because $2|H|\ge p+1>p+\varepsilon$.
She is \EFone towards the dummy bundle $\{g_2\}$ after deleting $g_2$.
For Agent~$2$, deleting $g_1$ from $B^*_1$ leaves value $|H|$, while
\[
        v_2(B^*_2)=q-|H|\ge |H|.
\]
She is also \EFone towards the dummy bundle after deleting $g_2$.
Finally, each dummy agent values only $h$, and the bundle containing $h$ becomes worthless to that agent after $h$ is deleted.
Thus every ordered pair of agents satisfies the \EFone condition, and $B^*$ is \EFone under $v'$.
\end{proof}

\section{Proof of Theorem~\ref{thm:worst} (Missing Parts)}
\label{app:ef1-computations}


\lemmaone*

\begin{proof}
Suppose instead that $B_1$ contains at least three goods from $D$.  
Since $v_2(\Goods)=8R$, Agent~$2$'s \EFone condition with respect to $B_1$ implies the necessary inequality
\begin{equation}
        2v_2(B_1)-\max_{g\in B_1}v_2(g)\le 8R.
        \label{eq:guard-necessary}
\end{equation}

First suppose $g_2\in B_1$.  
Then $B_1$ also contains at least two goods from $\{g_1,g_3,g_4\}$.  
The two least valuable of these three goods for Agent~$2$ have total value $3R$, while $v_2(g_2)=3R-P$.  
Hence
\(
        v_2(B_1)\ge 6R-P.
\)
Moreover, since $R>P$, the good $g_2$ is the most valuable good in $B_1$ for Agent~$2$.  
Therefore
\[
\begin{aligned}
        2v_2(B_1)-\max_{g\in B_1}v_2(g)
        &\ge
        2(6R-P)-(3R-P)\\
        &=9R-P>8R,
\end{aligned}
\]
contradicting~\eqref{eq:guard-necessary}.

It remains to consider the case $g_2\notin B_1$.  
Then $B_1$ contains $\{g_1,g_3,g_4\}$.  
If $B_1$ also contains a tail good, then $v_2(B_1)\ge 5R+1$ and $\max_{g\in B_1}v_2(g)=2R$, so
\[
        2v_2(B_1)-\max_{g\in B_1}v_2(g)
        \ge 2(5R+1)-2R
        =8R+2
        >8R,
\]
again contradicting~\eqref{eq:guard-necessary}.  
The only remaining possibility is $B_1=\{g_1,g_3,g_4\}$.  
But then $B_2=\{g_2\}\cup T$, and Agent~$1$ is not \EFone towards $B_2$: after removing $g_2$, Agent~$1$ still values $B_2$ at $3P$, while $v'_1(B_1)=3P-\varepsilon$.  
This final contradiction proves the lemma.
\end{proof}


\lemmatwo*

\begin{proof}
Suppose, for contradiction, that
\[
        \dist(A,B)\le t-1.
\]
Let
\(
        S=B_1\cap D,
        \qquad
        \tau=|B_1\cap T|.
\)

By Lemma~\ref{lem:1}, $|S|\le 2$.  
Let $\ell$ be the number of goods from $\{g_1,g_3,g_4\}$ that are not in $S$, and let $e=1$ if $g_2\in S$ and $e=0$ otherwise.  
The $\tau$ tail goods in $B_1$, the $\ell$ original distinguished goods missing from $B_1$, and the possible good $g_2$ entering $B_1$ all change owner.  
Hence
\begin{equation}
        \tau+\ell+e\le \dist(A,B)\le t-1.
        \label{eq:distance-budget}
\end{equation}

Agent~$1$'s \EFone condition towards $B_2$ requires
\begin{equation}
        2v'_1(B_1)+\max_{g\in B_2}v'_1(g)\ge v'_1(\Goods)=7P-\varepsilon.
        \label{eq:agent-one-ef1}
\end{equation}
We show that \eqref{eq:agent-one-ef1} is impossible.  
There are four cases, according to whether $g_1$ and $g_2$ belong to $S$.

If $g_1\in S$ and $g_2\notin S$, then the largest possible value of the distinguished part of $B_1$ is obtained from $\{g_1,g_3\}$; also $\ell\ge 1$ and $e=0$, so \eqref{eq:distance-budget} gives $\tau\le t-2$.  
Since $g_2\in B_2$, the largest good in $B_2$ for Agent~$1$ has value at most $P$.
Let $\delta=m-3t$. Notice that $\delta\in\{0,1,2\}$.
Therefore
\[
\begin{aligned}
        2v'_1(B_1)+\max_{g\in B_2}v'_1(g)
        &\le
        2\bigl((P+3-\varepsilon)+(P-1)\\
        &\qquad +3(t-2)\bigr)+P \\
        &=7P-2\delta-2\varepsilon
        <7P-\varepsilon.
\end{aligned}
\]

If $g_1,g_2\in S$, then $S=\{g_1,g_2\}$, so $\ell=2$ and $e=1$.  
Hence $\tau\le t-4$.  
The largest good remaining in $B_2$ for Agent~$1$ has value at most $P-1$.  
Thus
\[
\begin{aligned}
        2v'_1(B_1)+\max_{g\in B_2}v'_1(g)
        &\le
        2\bigl((P+3-\varepsilon)+P\\
        &\qquad +3(t-4)\bigr)+(P-1) \\
        &=7P-(11+2\delta)-2\varepsilon
        <7P-\varepsilon.
\end{aligned}
\]

If $g_1\notin S$ and $g_2\in S$, then the largest possible value of the distinguished part of $B_1$ is obtained from $\{g_2,g_3\}$; also $\ell\ge 2$ and $e=1$, so $\tau\le t-4$.  
The largest good in $B_2$ for Agent~$1$ has value at most $P+3-\varepsilon$.  
Therefore
\[
\begin{aligned}
        2v'_1(B_1)+\max_{g\in B_2}v'_1(g)
        &\le
        2\bigl(P+(P-1)+3(t-4)\bigr)\\
        &\qquad +(P+3-\varepsilon) \\
        &=7P-\varepsilon-(15+2\delta)
        <7P-\varepsilon.
\end{aligned}
\]

Finally, if $g_1\notin S$ and $g_2\notin S$, then the largest possible value of the distinguished part of $B_1$ is obtained from $\{g_3,g_4\}$; also $\ell\ge 1$ and $e=0$, so $\tau\le t-2$.  
The largest good in $B_2$ for Agent~$1$ has value at most $P+3-\varepsilon$.  
Hence
\[
\begin{aligned}
        2v'_1(B_1)+\max_{g\in B_2}v'_1(g)
        &\le
        2\bigl((P-1)+(P-2)\\
        &\qquad +3(t-2)\bigr)+(P+3-\varepsilon) \\
        &=7P-\varepsilon-(7+2\delta)
        <7P-\varepsilon.
\end{aligned}
\]

In each case, \eqref{eq:agent-one-ef1} fails.  
This contradicts the assumption that $B$ is \EFone.
Therefore every \EFone allocation under $v'$ has allocation distance at least
$t$ from $A$.
\end{proof}

It remains to show that the lower bound is tight for the constructed instance.
Let $H\subseteq T$ be any set of $t-1$ tail goods, and define
\[
        B^*_1=\{g_1,g_3\}\cup H,
        \qquad
        B^*_2=\Goods\setminus B^*_1.
\]
Compared with $A$, this allocation moves $g_4$ from Agent~$1$ to Agent~$2$ and
moves the $t-1$ goods of $H$ from Agent~$2$ to Agent~$1$.  
Therefore
\begin{equation}
        \dist(A,B^*)=t.
        \label{eq:tight-repair-distance}
\end{equation}

For Agent~$1$,
\[
        v'_1(B^*_1)=(P+3-\varepsilon)+(P-1)+3(t-1).
\]
After removing $g_2$ from $B^*_2$, Agent~$1$ values the remaining bundle at
\[
        (P-2)+3(P-(t-1)).
\]
The difference between her own value and this value is
\[
\begin{aligned}
        &\bigl((P+3-\varepsilon)+(P-1)+3(t-1)\bigr)\\
        &\qquad-\bigl((P-2)+3(P-(t-1))\bigr) \\
        &=6-2\delta-\varepsilon>0,
\end{aligned}
\]
where the final inequality uses $\delta\le 2$ and $\varepsilon<1$.
Thus Agent~$1$ satisfies \EFone.
For Agent~$2$,
\[
        v_2(B^*_1)=3R+(t-1),
        \qquad
        \max_{g\in B^*_1}v_2(g)=2R.
\]
After removing a most valuable good from $B^*_1$, Agent~$2$ values the remainder at $R+(t-1)$.
Her own bundle has value
\[
        v_2(B^*_2)=8R-(3R+t-1)=5R-(t-1).
\]
Since
\[
        5R-(t-1)-\bigl(R+(t-1)\bigr)
        =4R-2(t-1)>0,
\]
Agent~$2$ also satisfies \EFone.

Therefore $B^*$ is an \EFone repair under $v'$ at allocation distance $t$ from $A$.
Together with Lemma~\ref{lem:2} and \eqref{eq:tight-repair-distance}, this proves that the repair distance of the constructed instance is exactly $t=\lfloor m/3\rfloor$. \qed



\section{Pareto-Optimal \EFone Allocations}\label{app:EF1&fPO}

In this section, we consider \EFone allocations that are additionally required to be f\PO. We obtain two results for two different regimes: first, a positive result for the case \(n=2\), and then a negative result for the case \(n\geq 3\). Our positive result applies to every \EFone and \PO allocation, where \PO is a weaker notion than f\PO. Specifically, an allocation \(A\) is \emph{Pareto optimal} (\PO) if there is no allocation \(A'\) such that \(v_i(A'_i)\geq v_i(A_i)\) for every agent \(i\), with strict inequality for at least one agent. Our negative result, on the other hand, applies even to utilitarian-welfare-maximizing allocations, that is, allocations that maximize \(\sum_i v_i(A_i)\) over all allocations \(A\). Such allocations are f\PO and hence also \PO.

We begin with the positive result.

\begin{proposition}\label{prop:ef1_po_two_agent}
\emph{For every two-agent instance with valuation profile $v$, every infinitesimal perturbation $v'$ of $v$, and every Pareto-optimal \EFone allocation $A$ under $v$, we have $d(A,\Aefp)\leq 1$.}
\end{proposition}
\begin{proof}
Let \((i,h)\) be the agent-item pair affected by the perturbation, and let \(j\neq i\) be the other agent. If \(A\) remains \EFone under \(v'\), then \(d(A,\Aefp)=0\), so suppose that \(A\) is not \EFone under \(v'\).

Only agent \(i\)'s valuation changes. Hence agent \(j\)'s \EFone condition remains valid, and it is agent \(i\)'s \EFone condition towards \(j\) that fails. In particular, \(A_j\neq\varnothing\). Choose
\(g\in\operatorname*{arg\,max}_{x\in A_j}v_i(x)\).
Since \(A\) is \EFone under \(v\), we have
\(v_i(A_i)\geq v_i(A_j\setminus\{g\})\).
This inequality cannot be strict, because an infinitesimal perturbation preserves strict comparisons between bundles. Therefore
\(v_i(A_i)=v_i(A_j\setminus\{g\})\).

Move \(g\) from agent \(j\) to agent \(i\), and let
\[
B_i=A_i\cup\{g\},
\qquad
B_j=A_j\setminus\{g\}.
\]

We first show that agent \(i\) is \EFone under \(v'\).

Suppose first that the perturbation decreases the value of \(h\), and write
\(v'_i(h)=v_i(h)-\varepsilon\), where \(\varepsilon>0\). Since \(A\) is not \EFone under \(v'\), the good \(h\) must belong to \(A_i\). Indeed, decreasing the value of a good in \(A_j\) cannot increase agent \(i\)'s \EFone benchmark for \(A_j\).

Because the value of \(h\) is decreased while valuations remain nonnegative, \(v_i(h)>0\), and hence \(v_i(A_i)>0\). The tightness equality then gives \(v_i(A_j\setminus\{g\})>0\). Since \(g\) is a most valuable good in \(A_j\), it follows that \(v_i(g)>0\). Comparing the bundles \(\{g\}\) and \(\varnothing\) gives \(\Delta_i(v)\leq v_i(g)\), and infinitesimality therefore implies \(\varepsilon<v_i(g)\).

Consequently,
\(v'_i(B_i)=v_i(A_i)+v_i(g)-\varepsilon>v_i(A_i)\).
Since \(h\in A_i\), the value of \(B_j\) is unchanged, and thus
\(v'_i(B_j)=v_i(A_j\setminus\{g\})=v_i(A_i)\).
Agent \(i\) is therefore envy-free at \(B\).

Suppose now that the perturbation increases the value of \(h\), and write
\(v'_i(h)=v_i(h)+\varepsilon\), where \(\varepsilon>0\). Since \(A\) is not \EFone under \(v'\), the good \(h\) must belong to \(A_j\). If \(h\in A_i\), agent \(i\)'s value for her own bundle would increase while her value for \(A_j\) would remain unchanged.

Moreover, \(h\) cannot be a most valuable good in \(A_j\). Otherwise, removing \(h\) would give
\(v'_i(A_j\setminus\{h\})=v_i(A_j\setminus\{h\})\leq v_i(A_i)=v'_i(A_i)\),
so \(A\) would remain \EFone. Hence \(v_i(h)<v_i(g)\). This strict comparison is preserved by the infinitesimal perturbation, so
\(v_i(h)+\varepsilon=v'_i(h)<v'_i(g)=v_i(g)\).
In particular, \(\varepsilon<v_i(g)\), and \(g\neq h\).

It follows that
\(v'_i(B_i)=v_i(A_i)+v_i(g)>v_i(A_i)+\varepsilon\).
Since \(h\in B_j\), we also have
\(v'_i(B_j)=v_i(A_j\setminus\{g\})+\varepsilon=v_i(A_i)+\varepsilon\).
Thus agent \(i\) is again envy-free at \(B\).

It remains to verify agent \(j\)'s \EFone condition. We claim that
\(v_j(A_j\setminus\{g\})\geq v_j(A_i)\).
Otherwise, consider the allocation \(C\) defined by
\(C_i=A_j\setminus\{g\}\) and \(C_j=A_i\cup\{g\}\).
Agent \(i\)'s utility would remain unchanged, since
\(v_i(C_i)=v_i(A_j\setminus\{g\})=v_i(A_i)\).
Agent \(j\)'s utility would strictly increase, because
\(v_j(C_j)-v_j(A_j)=v_j(A_i)-v_j(A_j\setminus\{g\})>0\).
This would contradict Pareto optimality of \(A\).

Therefore, removing \(g\) from \(B_i\) eliminates agent \(j\)'s envy:
\(v'_j(B_j)=v_j(A_j\setminus\{g\})\geq v_j(A_i)=v'_j(B_i\setminus\{g\})\).
Hence \(B\in\Aefp\). Since \(B\) is obtained from \(A\) by moving one good,
\[
d(A,\Aefp)\leq d(A,B)=1. \qedhere
\]
\end{proof}

Next, we prove the negative result.


\efoneponagents*

\begin{proof}
Fix \(n\geq3\) and \(m\geq8\), and set
\[
K=\left\lfloor\frac{m-4}{2}\right\rfloor,
\qquad
L=2K+1.
\]
Thus \(K\geq2\) and \(2K+4\leq m\).

There are three distinguished items \(h,g,x\) and a set \(Z=\{z_1,\ldots,z_L\}\) of \(L\) small items. If \(2K+4<m\), the remaining item is a null item, valued at zero by every agent.

The valuations of agents \(1,2,3\) are given by
\[
\begin{array}{c|cccc}
& h & g & x & z\in Z\\ \hline
v_1 & 1 & 1 & 1 & 0\\
v_2 & 0 & K & K & 1\\
v_3 & 0 & 0 & 0 & 2
\end{array}
\]
Every null item has value zero to every agent. If \(n>3\), every agent \(r\in\{4,\ldots,n\}\) values every item at zero.

Consider the allocation
\[
A_1=\{h\},
\qquad
A_2=\{g,x\},
\qquad
A_3=Z,
\]
with all null items assigned arbitrarily and all agents \(r\geq4\) receiving the empty bundle.

We first verify that \(A\) maximizes utilitarian welfare. Item \(h\) is assigned to agent \(1\), who has maximum value for it. Each of \(g\) and \(x\) is assigned to agent \(2\), who has maximum value for it because \(K\geq2>1\). Every item \(z\in Z\) is assigned to agent \(3\), who values it at \(2>1=v_2(z)\). Null items contribute zero welfare regardless of their owners. Thus every item is assigned to an agent having maximum value for it.

We next show that this implies that $A$ is f\PO. Let \((q_{r,y})_{r\in N,y\in M}\) be any fractional allocation, so \(q_{r,y}\geq0\) and \(\sum_{r=1}^n q_{r,y}=1\) for every item \(y\). Its utilitarian welfare satisfies
\[
\begin{aligned}
\sum_{r=1}^n\sum_{y\in M}q_{r,y}v_r(y)
&=
\sum_{y\in M}\sum_{r=1}^n q_{r,y}v_r(y)\\
&\leq
\sum_{y\in M}\max_{r\in N}v_r(y).
\end{aligned}
\]
As observed above, \(A\) attains equality, so it also maximizes utilitarian welfare over all fractional allocations.  Hence \(A\) is fractionally Pareto optimal and, in particular, Pareto optimal.

We next verify that \(A\) is \EFone. Agent \(1\)'s utility is \(v_1(A_1)=1\), and her \EFone benchmark for agent \(2\)'s bundle is \(v_1(A_2)-\max_{y\in A_2}v_1(y)=2-1=1\). She assigns zero value to agent \(3\)'s bundle. Agent \(2\)'s utility is \(v_2(A_2)=2K\), and her \EFone benchmark for agent \(3\)'s bundle is \(v_2(A_3)-\max_{z\in A_3}v_2(z)=L-1=2K\). She assigns zero value to agent \(1\)'s bundle. Agent \(3\) values only her own bundle, and every agent \(r\geq4\) values every bundle at zero. Therefore \(A\) is \EFone.

Set \(i=1\), and let \(v'\) be any infinitesimal perturbation obtained by decreasing agent \(1\)'s value for \(h\) from \(1\) to \(1-\varepsilon\). Since \(\Delta_1(v)=1\), we have \(0<\varepsilon<1\). Allocation \(A\) is no longer \EFone under \(v'\), because \(v'_1(A_1)=1-\varepsilon<1=v'_1(A_2)-\max_{y\in A_2}v'_1(y)\).

Let \(B\in\Aefp\). Let \(c=|\{g,x\}\cap B_2|\) be the number of distinguished items \(g,x\) that remain with agent \(2\). We first claim that \(c\leq1\). Suppose instead that both \(g\) and \(x\) remain in \(B_2\). Agent \(1\)'s \EFone benchmark for \(B_2\) is then at least \(1\). Since agent \(1\) values every item outside \(\{h,g,x\}\) at zero, and both \(g\) and \(x\) belong to \(B_2\), her utility for \(B_1\) is at most \(1-\varepsilon\), contradicting \EFone. Thus at least one of \(g,x\) changes owner.

Let \(z_2=|Z\cap B_2|\), \(z_3=|Z\cap B_3|\), and \(s=L-z_3\). Thus \(s\) is the number of small items that no longer belong to agent \(3\). Every such item has changed owner, and \(z_2\leq s\).

Since \(c\leq1\), agent \(2\)'s utility for her own bundle satisfies \(v_2(B_2)=cK+z_2\leq K+z_2\). On the other hand, agent \(3\)'s bundle contains \(z_3\) small items, each worth one to agent \(2\). Regardless of which other items belong to \(B_3\), removing one item from \(B_3\) leaves agent \(2\)-value at least \(z_3-1\). Therefore, agent \(2\)'s \EFone condition toward agent \(3\) implies
\[
K+z_2
\geq
z_3-1
=
2K-s.
\]
Hence \(z_2+s\geq K\). Since \(z_2\leq s\), it follows that \(2s\geq K\), and therefore \(s\geq\left\lceil K/2\right\rceil\).

At least one of \(g,x\) changes owner, and at least \(s\geq\left\lceil K/2\right\rceil\) small goods change owner. Consequently,
\[
\begin{aligned}
d(A,B)
\geq
1+\left\lceil\frac K2\right\rceil
\geq
1+\frac{m-5}{4}
=
\frac{m-1}{4},
\end{aligned}
\]
where the penultimate inequality uses \(K=\lfloor(m-4)/2\rfloor\geq(m-5)/2\). Since \(B\in\Aefp\) was arbitrary, \(d(A,\Aefp)\geq(m-1)/4\).
\end{proof}

\section{EFX Allocations}\label{app:EFX}




\efxlowerbound*

\begin{proof}
Let \(S=\{x,s_1,\ldots,s_{k-2}\}\) and \(T=\{t_1,\ldots,t_k\}\). Thus \(|S|=k-1\), \(|T|=k\), and \(m=2k-1\). Consider the allocation \(A=(S,T)\).

Under the original profile \(v\), the agents' values are given by
\[
\begin{array}{c|ccc}
& x & s_i & t_j\\ \hline
v_1 & 1 & 1 & 1\\
v_2 & 0 & k & k-2
\end{array}
\]
Let \(v'\) be obtained from \(v\) by changing only agent \(1\)'s value for \(x\), with \(v'_1(x)=1-\varepsilon\) for some \(0<\varepsilon<1\). Since \(\Delta_1(v)=1\), this is an infinitesimal perturbation.




We first verify that \(A\) is \EFX. For agent \(1\), \(v_1(S)=k-1=v_1(T\setminus\{t_j\})\) for every \(t_j\in T\), so all of her \EFX inequalities hold with equality. Agent \(2\) is envy-free because \(v_2(S)=v_2(T)=k(k-2)\). Consequently, \(A\) is \EFX.

Under the perturbed profile, \(v'_1(S)=k-1-\varepsilon\), whereas \(v'_1(T\setminus\{t_j\})=k-1\) for every \(t_j\in T\). Therefore, \(A\notin\Aefp\).

Let \(B=(B_1,B_2)\) be any allocation in \(\Aefp\). Define \(p=|T\cap B_1|\), so that \(p\) items originally assigned to agent \(2\) are assigned to agent \(1\), and let
\(r=|\{s_1,\ldots,s_{k-2}\}\cap B_2|\). Finally, define
\[
h=
\begin{cases}
1,&x\in B_2,\\
0,&x\in B_1.
\end{cases}
\]
Thus \(d(A,B)=p+r+h\).

We first use agent \(1\)'s \EFone condition. Her values for the two bundles are
\begin{align*}
v'_1(B_1)
&=
k-1-\varepsilon+p-r-h(1-\varepsilon),\\
v'_1(B_2)
&=
k-p+r+h(1-\varepsilon).    
\end{align*}

Suppose first that \(h=0\).
If $B_2=\emptyset$, the \EFone condition is immediate.
Otherwise,
agent \(1\)'s \EFone condition requires \(k-1-\varepsilon+p-r\geq k-p+r-1\), and hence \(2(p-r)\geq\varepsilon\). Since \(p-r\) is an integer, it follows that \(p\geq r+1\).

Suppose instead that \(h=1\). If \(B_2=\{x\}\), then \(p=k\) and \(r=0\), so \(p\geq r+1\). Otherwise, \(B_2\) contains an item of value \(1\) to agent \(1\), and her \EFone condition requires \(k-2+p-r\geq k-p+r-\varepsilon\). Equivalently, \(2(p-r-1)+\varepsilon\geq0\). Since \(0<\varepsilon<1\) and \(p-r-1\) is an integer, this again implies \(p\geq r+1\). Thus every allocation in \(\Aefp\) satisfies \(p\geq r+1\).

We next use agent \(2\)'s \EFone condition. Assume first that \(r\leq k-3\), so that \(B_1\) contains at least one item \(s_i\), worth \(k\) to agent \(2\). Her values for the two bundles are
\begin{align*}
v_2(B_2)
&=
(k-p)(k-2)+rk,\\
v_2(B_1)
&=
(k-2-r)k+p(k-2).    
\end{align*}
The most valuable removable item in \(B_1\) has value \(k\). Therefore, \EFone requires
\[
(k-p)(k-2)+rk
\geq
(k-2-r)k+p(k-2)-k.
\]
After simplification, this gives \(2rk+k\geq2p(k-2)\). Combining this inequality with \(p\geq r+1\) yields \(2rk+k\geq2(r+1)(k-2)\), or equivalently \(4r\geq k-4\). Since \(r\) is an integer, \(r\geq\left\lceil (k-4)/4\right\rceil\). It follows that
\[
\begin{aligned}
d(A,B)
&=p+r+h\\
&\geq p+r\\
&\geq 2r+1\\
&\geq
2\left\lceil\frac{k-4}{4}\right\rceil+1.
\end{aligned}
\]

The only remaining case is \(r=k-2\). In this case, \(d(A,B)\geq r=k-2\), which is at least the claimed lower bound. Thus the bound holds in all cases.

Finally, since \(m=2k-1\),
\[
d(A,B)
\geq
2\left\lceil\frac{k-4}{4}\right\rceil+1
=
\frac{m}{4}-O(1).
\]
Since \(B\in\Aefp\) was arbitrary, the result follows.
\end{proof}

\section{Proof of Theorem~\ref{thm:MNW} (Missing Parts)}\label{app:MNW}


\mnwoneitemupperbound*

\begin{proof}
Let \((i,h)\) be the agent-item pair affected by the perturbation. If
\(v'_i(h)=v_i(h)\), the claim is immediate, so assume that
\(\varepsilon=\lvert v'_i(h)-v_i(h)\rvert>0\).

Write \(u_r=v_r(A_r)\) for every agent \(r\). Since \(m\geq n\) and all
item values are strictly positive, there exists an allocation that gives every
agent positive utility. Hence the maximum Nash product is positive, and
therefore \(u_r>0\) for every \(r\in\Agents\).

Moreover, \(A\) is \EFone under \(v\), since every Nash-welfare-maximizing
allocation is \EFone~\cite{CaragiannisEtAl2019}.

For every agent \(p\), define
\[
F_p(S)=v_p(S)-\max_{g\in S}v_p(g),
\]
with \(F_p(\varnothing)=0\).

We first establish the following fact. If \(F_p(A_q)=u_p\) for two distinct
agents \(p,q\), then transferring any good from \(A_q\) to \(p\) preserves
the Nash product.

Indeed, \(F_p(A_q)=u_p>0\) implies that \(A_q\neq\varnothing\). For each
\(g\in A_q\), let
\[
a_g=v_p(g),
\qquad
b_g=v_q(g),
\qquad
M=\max_{x\in A_q}a_x.
\]
If \(g\) were transferred from \(q\) to \(p\), the utilities of these two
agents would become \(u_p+a_g\) and \(u_q-b_g\), respectively. Since \(A\)
maximizes Nash welfare,
\[
(u_p+a_g)(u_q-b_g)\leq u_pu_q,
\]
and therefore
\[
\frac{b_g}{u_q}\geq\frac{a_g}{u_p+a_g}.
\]
Since \(\sum_{g\in A_q}b_g=u_q\), while \(F_p(A_q)=u_p\) gives
\(\sum_{g\in A_q}a_g=u_p+M\), we obtain
\[
1
=
\sum_{g\in A_q}\frac{b_g}{u_q}
\geq
\sum_{g\in A_q}\frac{a_g}{u_p+a_g}
\geq
\sum_{g\in A_q}\frac{a_g}{u_p+M}
=
1.
\]
Thus equality holds throughout. In particular, since
\(\frac{b_g}{u_q}\geq\frac{a_g}{u_p+a_g}\) for every \(g\in A_q\) and the
two sides have equal sums,
\[
\frac{b_g}{u_q}=\frac{a_g}{u_p+a_g}
\qquad\text{for every }g\in A_q.
\]
Equivalently,
\[
(u_p+a_g)(u_q-b_g)=u_pu_q.
\]
Hence transferring any \(g\in A_q\) from \(q\) to \(p\) preserves the Nash
product. The resulting allocation is therefore also Nash-welfare maximizing.

We now consider the perturbation. If \(v'_i(h)<v_i(h)\) and \(h\notin A_i\),
then agent \(i\)'s own utility is unchanged. Moreover, for every other bundle
and every possible good removed from that bundle, the value of the remaining
bundle either stays unchanged or decreases. Thus none of agent \(i\)'s
\EFone benchmarks increases, and \(A\) remains \EFone. Likewise, if
\(v'_i(h)>v_i(h)\) and \(h\in A_i\), then agent \(i\)'s own utility increases,
while her values for all other bundles remain unchanged. Hence \(A\) again
remains \EFone.

It remains to consider two cases: (i) \(v'_i(h)<v_i(h)\) and \(h\in A_i\),
and (ii) \(v'_i(h)>v_i(h)\) and \(h\in A_j\) for some \(j\neq i\). If \(A\)
remains \EFone, there is nothing to prove. We therefore assume that \(A\) is
not \EFone under \(v'\) and construct an \EFone allocation \(B\) by
transferring a single good \(g\) to agent \(i\).

Consider first case (i). If
\[
F_i(A_j)<u_i
\qquad\text{for every }j\neq i,
\]
then, for every \(j\neq i\), agent \(i\) strictly prefers \(A_i\) to
\(A_j\) after a most valuable good is removed from \(A_j\).
Observation~\ref{prop:preserve_strict} implies that each of these strict
comparisons is preserved by the infinitesimal perturbation. Hence \(A\)
would remain \EFone, contrary to our assumption. Therefore,
\[
F_i(A_j)=u_i
\]
for some \(j\neq i\). Choose any \(g\in A_j\).

Next, consider case (ii). Only agent \(i\)'s comparison with \(A_j\) can
become worse. If \(F_i(A_j)<u_i\), then the corresponding strict comparison
is preserved by Observation~\ref{prop:preserve_strict}, and \(A\) remains
\EFone. Therefore,
\[
F_i(A_j)=u_i;
\]
in this case, set \(g=h\).

In either case, transfer \(g\) from \(j\) to \(i\), and denote the resulting
allocation by \(B\). By the fact proved above, \(B\) is Nash-welfare
maximizing under \(v\), and hence is \EFone under \(v\). Since
\(v'_r=v_r\) for every \(r\neq i\), all agents other than \(i\) remain
\EFone at \(B\) under \(v'\).

We now check agent \(i\)'s \EFone inequalities. In case (ii), we
have \(g=h\), so \(h\in B_i\). Relative to \(v\), the perturbation therefore
only increases agent \(i\)'s value for her own bundle, while leaving her
values for every other bundle unchanged. Since \(i\) is \EFone at
\(B\) under \(v\), she is also \EFone at \(B\) under \(v'\).

Now consider case (i). We have
\begin{align*}
    v'_i(B_i)=u_i-\varepsilon+v_i(g)>u_i,
\end{align*}
because \(\varepsilon<\Delta_i(v)\leq v_i(g)\), where the second inequality
follows by comparing the bundles \(\{g\}\) and \(\varnothing\).

For every \(\ell\neq i,j\), we have \(B_\ell=A_\ell\), and hence
\(F_i(B_\ell)=F_i(A_\ell)\leq u_i\). Moreover,
\(B_j=A_j\setminus\{g\}\), and deleting a good cannot increase \(F_i\).
Indeed, let \(x\) be a most valuable good in \(A_j\). If \(x\neq g\), then
\(F_i(B_j)\leq v_i(A_j\setminus\{g,x\})\leq
v_i(A_j\setminus\{x\})=F_i(A_j)\). If \(x=g\), then
\(F_i(B_j)\leq v_i(A_j\setminus\{g\})=F_i(A_j)\). Thus
\(F_i(B_\ell)\leq u_i<v'_i(B_i)\) for every \(\ell\neq i\). Since \(h\in
B_i\), the perturbation does not affect agent \(i\)'s value for any bundle
\(B_\ell\) with \(\ell\neq i\). Therefore agent \(i\) is \EFone at \(B\)
under \(v'\).

Thus \(B\) is \EFone under \(v'\) and thus \(d(A,\Aefp)\leq 1\).
\end{proof}

\begin{proposition}\label{prop:mnw_to_mnw}
For every integer \(m\geq 2\), there exists a two-agent instance with \(m\) items and a strictly positive valuation profile \(v\) such that, for every \MNW allocation \(A\) under \(v\), there exists an infinitesimal perturbation \(v'\) of \(v\) satisfying
\[
d(A,\mathcal{A}'_{\mathrm{MNW}})=m,
\]
where \(\mathcal{A}'_{\mathrm{MNW}}\) denotes the set of Nash-welfare-maximizing allocations under \(v'\).
\end{proposition}

\begin{proof}
Fix an integer \(m\geq 2\), and let \(a=m-1\). Let
\[
R=\{g_1,\ldots,g_a\}
\]
be a set of \(a\) regular items, and let \(x\) be one distinguished item. Under the original profile \(v\), define
\[
\begin{array}{c|cc}
& g\in R & x\\ \hline
v_1 & 1 & a\\
v_2 & 1 & a
\end{array}
\]

We first characterize the \MNW allocations under \(v\). Let \(C\) be an allocation and let
$r=|C_2\cap R|$.
Suppose first that \(x\in C_1\). The Nash welfare of \(C\) is then
\[
v_1(C_1)\cdot v_2(C_2)
=
(2a-r)r
=
a^2-(a-r)^2
\leq a^2,
\]
with equality if and only if \(r=a\). Thus, among allocations satisfying \(x\in C_1\), the Nash welfare is uniquely maximized by
\[
C_1=\{x\},
\qquad
C_2=R.
\]
By symmetry, among allocations satisfying \(x\in C_2\), the Nash welfare is uniquely maximized by
\[
C_1=R,
\qquad
C_2=\{x\}.
\]
Consequently, the set of \MNW allocations under \(v\) is
\[
\mathcal{A}_{\mathrm{MNW}}
=
\left\{
(\{x\},R),(R,\{x\})
\right\}.
\]

Fix \(A\in\mathcal{A}_{\mathrm{MNW}}\). By symmetry, suppose that
\[
A_1=\{x\},
\qquad
A_2=R.
\]
Choose an arbitrary regular item \(g^\ast\in R\) and some \(0<\varepsilon<1\). Let \(v'\) be the single-value perturbation affecting the value of agent \(2\) for \(g^\ast\), satisfying $
v'_2(g^\ast)=1-\varepsilon$.
All other values remain unchanged. Since all bundle values under \(v_2\) are integers and there exist bundles whose values differ by \(1\), we have $\Delta_2(v)=1$.
Therefore, \(v'\) is an infinitesimal perturbation of \(v\).

Under the perturbation, the Nash welfare of every allocation weakly decreases. In particular, the Nash welfare of \(A\) decreases strictly, whereas that of \((R,\{x\})\) remains unchanged. Since \(A\) and \((R,\{x\})\) were the only \MNW allocations before the perturbation, it follows that \((R,\{x\})\) is the unique \MNW allocation after the perturbation.

Every item changes owner between \(A\) and \(B\) where $B=(R,\{x\})$. Therefore,
\[
d(A,\mathcal{A}'_{\mathrm{MNW}})
=
d(A,B)
=
m.
\]

For the other allocation in \(\mathcal{A}_{\mathrm{MNW}}\), the same argument applies after exchanging the roles of the two agents: decrease the value of the agent holding \(R\) for an arbitrary regular item by \(\varepsilon\). Hence, the claimed property holds for every \MNW allocation \(A\) under \(v\).
\end{proof}

\noindent

\mnwlowerbound*

\begin{proof}
Fix \(n\geq 3\) and \(m\geq n+1\).  
We define an instance with three distinguished items $h$, $g$, and $x$, and $m-3$ items partitioned into nonempty sets $P_3, \ldots, P_n$. 
This is possible because \(m-3\geq n-2\).  For each \(r\in\{3,\ldots,n\}\) and $z \in P_r$, we assign weight $w_{r,z} = 1/|P_r|$.

We first define auxiliary nonnegative valuations \(\bar v\).  Agent \(1\)
values each distinguished item at one and every other item at zero:
\[
\bar v_1(h)=\bar v_1(g)=\bar v_1(x)=1.
\]
Agent \(2\) values \(g\) and \(x\) at one and every other item at zero:
\[
\bar v_2(g)=\bar v_2(x)=1,
\qquad
\bar v_2(h)=0.
\]
For each \(r\in\{3,\ldots,n\}\), agent \(r\) values the items in \(P_r\)
according to their weights and values every other item at zero:
\[
\bar v_r(z)=w_{r,z}
\quad(z\in P_r).
\]
All unspecified auxiliary values are zero.

Consider the allocation
\[
A_1=\{h\},
\qquad
A_2=\{g,x\},
\qquad
A_r=P_r\quad(3\leq r\leq n).
\]
Its Nash product under \(\bar v\) is
\[
NW_{\bar v}(A)=1\cdot 2\cdot 1^{n-2}=2.
\]
For any allocation \(C\), every agent \(r\geq 3\) has utility at most one,
because the total \(\bar v_r\)-value of all items is one.  Moreover, using
only the three distinguished items, the product of agents \(1\) and \(2\)'s
utilities is at most two.  Indeed, agent \(2\) derives value only from
\(g\) and \(x\), while each of the three distinguished items has value at
most one to agent \(1\).  A direct check of the possible disjoint assignments
of \(h,g,x\) gives $\bar v_1(C_1)\bar v_2(C_2)\leq 2$.
It follows that $NW_{\bar v}(C)\leq 2$
for every allocation \(C\), so \(A\) is Nash-welfare maximizing under the
auxiliary valuations.

We now make all valuations strictly positive.  For a parameter \(\delta>0\),
retain every positive auxiliary value and replace every zero auxiliary value
by \(\delta\):
\[
v_r^\delta(z)
=
\begin{cases}
\bar v_r(z),&\bar v_r(z)>0,\\
\delta,&\bar v_r(z)=0.
\end{cases}
\]
There are only finitely many allocations.  Under the auxiliary valuations,
every allocation whose Nash product is two assigns every item \(z\in P_r\)
to agent \(r\), and assigns the distinguished items in one of the following
three ways:
\[
(\{h\},\{g,x\}),
\qquad
(\{h,g\},\{x\}),
\qquad
(\{h,x\},\{g\})
\]
for agents \(1\) and \(2\), respectively.  None of these allocations assigns
an item to an agent who has zero auxiliary value for it.  Their Nash products
therefore remain exactly $2$ under \(v^\delta\).

Every other allocation has auxiliary Nash product strictly below two.  By
continuity of the Nash product and finiteness of the set of allocations,
there exists \(\delta_0>0\) such that, for every
\(0<\delta<\delta_0\), every other allocation continues to have Nash product
strictly below $2$.  Fix such a \(\delta\).  Then all valuations are strictly
positive, and \(A\) is Nash-welfare maximizing under \(v^\delta\).

Let \(v=v^\delta\), set \(i=1\), and let \(v'\) be any infinitesimal
perturbation obtained by decreasing agent \(1\)'s value for \(h\) from one to
\(1-\varepsilon\). Since \(\Delta_1(v)\leq 1\), we have
\(0<\varepsilon<1\). Allocation \(A\) is not \EFone under \(v'\): agent
\(1\)'s perturbed utility for her own bundle is
\[
v'_1(A_1)=1-\varepsilon,
\]
whereas, after deleting either item from agent \(2\)'s bundle,
\[
v'_1(A_2\setminus\{g\})
=
v'_1(A_2\setminus\{x\})
=1.
\]
Therefore
$A\notin \Aefp$,
which implies
$d(A,\Aefp)\geq 1$. Equality follows from Proposition~\ref{lem:mnw_upper_bound}.
\end{proof}

\section{MNW and EFX allocations under Arbitrary Single-Value Perturbations}\label{app:arbitraryMNW&EFX}



\efxmnwlargeperturbations*

\begin{proof}
Let $R=\{g_1,\ldots,g_{2k}\}$
be a set of \(2k\) regular items, and let \(x\) be one special item. Under the
original profile \(v\), define
\[
\begin{array}{c|cc}
& g\in R & x\\ \hline
v_1 & 1 & 2k-2\\
v_2 & 2 & 4k-1
\end{array}
\]
and let \(v'\) be the single-value perturbation affecting the value of agent $2$ for item $x$ satisfying $
v'_2(x)=1$.

We first characterize \(\mathcal{A}_{\text{\EFX}}\). Let $A \in \mathcal{A}_{\text{EFX}}$ and \(r=|A_1\cap R|\).
Suppose first that \(x\in A_2\). If \(r\leq 2k-1\), then \(A_2\)
contains a regular item \(g\). Agent \(1\)'s \EFX condition with respect
to the removal of \(g\) requires
\[
v_1(A_1)=r
\geq
(2k-r-1)+(2k-2)
=
v_1(A_2\setminus\{g\}),
\]
which implies \(r\geq2k-1\). Agent \(2\)'s \EFX condition is automatically satisfied when \(x\in A_2\), since, for every regular item \(g\in A_1\),
\[
v_2(A_2)\geq 4k-1\geq v_2(A_1\setminus\{g\}).
\]

Suppose instead that \(x\in A_1\). If \(r=0\), then agent \(1\)'s \EFX condition fails because, for every regular item \(g\in A_2\),
\[
v_1(A_1)=2k-2<2k-1=v_1(A_2\setminus\{g\}).
\]
If \(r\geq 1\), then agent \(2\)'s \EFX condition is violated after removing any regular item \(g\in A_1\), since
\[
v_2(A_2)=4k-2r<4k+2r-3=v_2(A_1\setminus\{g\}).
\]
Hence,
\[
\mathcal{A}_{\text{\EFX}}
=
\left\{
\bigl(S,(R\setminus S)\cup\{x\}\bigr):
S\subseteq R,\ |S| \geq 2k-1 
\right\}.
\]

We next characterize \(\mathcal{A}_{\text{\MNW}}\). 
Let $A \in \mathcal{A}_{\text{MNW}}$ and let \(r=|A_1\cap R|\).
If \(x\in A_2\), then we define 
\begin{align*}
v_1(A_1) \cdot v_2(A_2) = r(8k-2r-1) \eqcolon P(r).
\end{align*}
Notice that for every $r \leq 2k-1$, it holds that $P(r+1) - P(r) = 8k-4r-3 > 0$. Thus \(P\) is uniquely maximized at \(r=2k\). 
If
\(x\in A_1\), then we define
\[
v_1(A_1) \cdot v_2(A_2) = (r+2k-2)(4k-2r) \eqcolon Q(r).
\]
Notice that  $Q(r+1)-Q(r)=2-4r < 0$ for every $r \geq 1$ and $Q(1) > Q(0)$ and so  \(Q\) is uniquely maximized at \(r=1\). Finally,
\[
P(2k)-Q(1)
=
2k(4k-1)-2(2k-1)^2
=
6k-2
>
0.
\]
Therefore,
\[
\mathcal{A}_{\text{MNW}}
=
\{(R,\{x\})\}
\subseteq
\mathcal{A}_{\text{EFX}}.
\]

We now characterize \(\Aefp\). Let \(B\in\Aefp\) and \(r=|B_1\cap R|\).
Suppose first that \(x\in B_2\). Since \(x\) is the most valuable item in \(B_2\) according to agent \(1\), her \EFone condition requires
\[
v'_1(B_1)=r\geq 2k-r=v'_1(B_2\setminus\{x\}),
\]
and hence \(r\geq k\). Agent \(2\)'s \EFone condition requires, for any regular item \(g\in B_1\),
\[
v'_2(B_2)=4k-2r+1\geq 2r-2=v'_2(B_1\setminus\{g\}).
\]
Since \(r\) is an integer, this implies \(r\leq k\). Therefore, \(r=k\).

Suppose instead that \(x\in B_1\). Agent \(1\)'s \EFone condition holds if and only if \(r\geq 1\). Indeed, when \(r=0\), for every regular item \(g\in B_2\),
\[
v'_1(B_1)=2k-2<2k-1=v'_1(B_2\setminus\{g\}).
\]
When \(r\geq 1\), agent \(2\)'s \EFone condition requires, for any regular item \(g\in B_1\),
\[
v'_2(B_2)=4k-2r\geq 2r-1=v'_2(B_1\setminus\{g\}),
\]
which is equivalent to \(r\leq k\). Consequently,
\[
\begin{aligned}
\Aefp
={}&
\left\{
\bigl(T,(R\setminus T)\cup\{x\}\bigr):
T\subseteq R,\ |T|=k
\right\}\\
&\cup
\left\{
\bigl(T\cup\{x\},R\setminus T\bigr):
T\subseteq R,\ 1\leq |T|\leq k
\right\}.
\end{aligned}
\]

We next bound the distance from \(\mathcal{A}_{\text{\EFX}}\) to \(\Aefp\). Let \(A\in\mathcal{A}_{\text{\EFX}}\). By the characterization above, \(A_1=S\subseteq R\) for some \(S\) satisfying \(|S|\geq 2k-1\).

Suppose first that \(B\in\Aefp\) satisfies \(x\in B_2\). Then \(B_1=T\subseteq R\) for some \(T\) with \(|T|=k\), and hence
\[
d(A,B)
=
|S\triangle T|
\geq
|S|-|T|
\geq
k-1.
\]
If instead \(x\in B_1\), then \(B_1=T\cup\{x\}\) for some \(T\subseteq R\) with \(|T|\leq k\). Therefore,
\[
d(A,B)
=
|S\triangle T|+1
\geq
|S|-|T|+1
\geq
k.
\]
The first bound is attained by taking \(|S|=2k-1\) and choosing \(T\subseteq S\) with \(|T|=k\). Since \(m=2k+1\), it follows that
\[
\min_{A\in\mathcal{A}_{\text{EFX}}}d(A,\Aefp)
=
k-1
=
\frac{m-3}{2}.
\]

Finally, consider the unique allocation \(A\in\mathcal{A}_{\text{MNW}}\), for which \(A_1=R\) and \(A_2=\{x\}\). Suppose first that \(B\in\Aefp\) satisfies \(x\in B_2\). Then \(B_1=T\subseteq R\) with \(|T|=k\), and hence
\[
d(A,B)=|R\setminus T|=k.
\]
If instead \(x\in B_1\), then \(B_1=T\cup\{x\}\) with \(|T|\leq k\), and therefore
\[
d(A,B)
=
|R\setminus T|+1
=
2k-|T|+1
\geq
k+1.
\]
Thus,
\[
\min_{A\in\mathcal{A}_{\text{MNW}}}d(A,\Aefp)
=
k
=
\frac{m-1}{2}.
\]
This completes the proof.
\end{proof}

\section{Proof of Theorem~\ref{thm:RR} (Missing Parts)}\label{app:RR}


\rrlinearlowerbound*

\begin{proof}
Fix \(n\geq 3\). For every \(j,r\in\{1,\ldots,n\}\), let \(g_{j,r}\)
be a good. Thus $M=\{g_{j,r}:1\leq j,r\leq n\}$.
and \(m=n^2\). Index the goods as follows:
\[
\begin{aligned}
&g_{1,1},\, g_{2,1},\, \dots,\, g_{n,1},\\
&g_{1,2},\, g_{2,2},\, \dots,\, g_{n,2},\\
&\hspace{2.5em}\vdots\\
&g_{1,n},\, g_{2,n},\, \dots,\, g_{n,n}.
\end{aligned}
\]

Agent \(1\) values every good at zero. For each agent
\(i\in\{2,\ldots,n\}\), define $k_i=n-i+1$.
Agent \(i\) values the first \(k_i\) goods intended for herself and the
first \(k_i+1\) goods intended for the preceding agent at one:
\[
v_i(g_{i,r})=1
\qquad
(1\leq r\leq k_i),
\]
\[
v_i(g_{i-1,r})=1
\qquad
(1\leq r\leq k_i+1),
\]
and values every other good at zero.

Run round-robin in the fixed order of agents $(1,2,\ldots,n)$. We assume that when agents choose items in round-robin, they break ties in favor of lower-indexed items.
We claim that the resulting allocation is
\[
A_j=\{g_{j,1},\ldots,g_{j,n}\}
\qquad
(j=1,\ldots,n).
\]
Indeed, agent \(1\) always selects the lowest-indexed remaining good and
therefore selects \(g_{1,r}\) in round \(r\). Consider an agent
\(i\geq 2\) in round \(r\). If \(r\leq k_i\), then \(g_{i,r}\) has value
one, and it has lower index than every other remaining good of value one to
agent \(i\). Hence agent \(i\) selects \(g_{i,r}\). If \(r>k_i\), then
agent \(i-1\) has already selected \(g_{i-1,r}\), and every good that remains
has value zero to agent \(i\). The lower-index tie-breaking rule again makes
agent \(i\) select \(g_{i,r}\). Thus the displayed allocation is produced by
round-robin.

We next verify that \(A\) is \EFone under \(v\). Agent \(1\) values every
bundle at zero. For every \(i\geq 2\), $v_i(A_i)=k_i$.
The only other bundle that agent \(i\) values positively is \(A_{i-1}\), and
\[
v_i(A_{i-1})=k_i+1,
\qquad
\max_{g\in A_{i-1}}v_i(g)=1.
\]
Therefore
\[
v_i(A_{i-1})-\max_{g\in A_{i-1}}v_i(g)=k_i=v_i(A_i).
\]
Hence \(A\) is \EFone.

Now decrease only agent \(n\)'s value for \(g_{n,1}\):
\[
v'_n(g_{n,1})=1-\varepsilon,
\qquad
0<\varepsilon<1.
\]
All other values remain unchanged. Agent \(n\)'s original item values are
zero or one, so all distinct bundle values differ by at least one and $\Delta_n(v)=1$.
Thus the perturbation is infinitesimal.

Since \(k_n=1\), $v'_n(A_n)=1-\varepsilon$.
Agent \(n\) values \(g_{n-1,1}\) and \(g_{n-1,2}\) at one, so
\[
v'_n(A_{n-1})
-
\max_{g\in A_{n-1}}v'_n(g)
=
2-1
=
1.
\]
Consequently, \(A\) is not \EFone under \(v'\).

We now prove the lower bound. For every \(j\in\{1,\ldots,n-1\}\), define
\[
C_j
=
\{g_{j,1},\ldots,g_{j,n-j+1}\}.
\]
Notice that \(C_j\) is precisely the set of goods in \(A_j\) that agent
\(j+1\) values at one. For \(j\geq 2\), it is also precisely the set of
goods in \(A_j\) that agent \(j\) values at one.

Let $B\in\Aefp$.
We claim that
\[
C_j\not\subseteq B_j
\qquad
\text{for every }j\in\{1,\ldots,n-1\}.
\]

We first prove the claim for \(j=n-1\). Suppose that
\[
C_{n-1}=\{g_{n-1,1},g_{n-1,2}\}\subseteq B_{n-1}.
\]
Neither of these goods can then belong to \(B_n\). Since these two goods and
\(g_{n,1}\) are the only goods of positive value to agent \(n\), $v'_n(B_n)\leq 1-\varepsilon$.
On the other hand, \(B_{n-1}\) contains two goods of value one to agent
\(n\), and therefore
\[
v'_n(B_{n-1})
-
\max_{g\in B_{n-1}}v'_n(g)
\geq 1,
\]
contradicting agent \(n\)'s \EFone condition. Thus $C_{n-1}\not\subseteq B_{n-1}$.

We proceed by backward induction. Fix $j\in\{2,\ldots,n-1\}$
and suppose that $C_j\not\subseteq B_j$.
Set
\[
k=|C_j|=n-j+1.
\]
Suppose, toward a contradiction, that $C_{j-1}\subseteq B_{j-1}$.
Agent \(j\) values every good in \(C_j\cup C_{j-1}\) at one and every other
good at zero. Since at least one good of \(C_j\) is absent from \(B_j\), and
no good of \(C_{j-1}\) can belong to \(B_j\), we have
$v_j(B_j)\leq k-1$.
However,
$|C_{j-1}|=k+1$,
and all of these goods remain in \(B_{j-1}\). Therefore
\[
v_j(B_{j-1})
-
\max_{g\in B_{j-1}}v_j(g)
\geq
(k+1)-1
=
k.
\]
This contradicts agent \(j\)'s \EFone condition. Hence
\[
C_{j-1}\not\subseteq B_{j-1}.
\]
The backward induction proves the claim.

For every \(j\in\{1,\ldots,n-1\}\), at least one good originally belonging
to \(A_j\) is therefore absent from \(B_j\). These are goods from distinct
original bundles, so at least \(n-1\) goods change owner:
\[
d(A,B)\geq n-1.
\]
Since \(B\in\Aefp\) was arbitrary,
\[
d(A,\Aefp)\geq n-1.
\]

It remains to show that this bound is attained. Define an allocation \(B^*\)
by cyclically shifting the first-round goods of agents
\(1,\ldots,n-1\):
\[
B^*_1
=
\bigl(A_1\setminus\{g_{1,1}\}\bigr)
\cup
\{g_{n-1,1}\},
\]
\[
B^*_i
=
\bigl(A_i\setminus\{g_{i,1}\}\bigr)
\cup
\{g_{i-1,1}\}
\qquad
(2\leq i\leq n-1),
\]
and $B^*_n=A_n$.
Exactly \(n-1\) goods change owner, so
\[
d(A,B^*)=n-1.
\]

Agent \(1\) values every bundle at zero. Agent \(n\)'s own utility is
\(1-\varepsilon\). The two goods she values in \(A_{n-1}\) are separated
between \(B^*_{n-1}\) and \(B^*_1\), so every other bundle has \EFone
benchmark zero for agent \(n\).

Finally, fix \(i\in\{2,\ldots,n-1\}\). Agent \(i\) loses the good
\(g_{i,1}\), worth one, and receives \(g_{i-1,1}\), also worth one. Hence
$v_i(B^*_i)=k_i$.
Agent \(i\) has exactly \(2k_i+1\) goods of positive value in total, and
\(B^*_i\) contains \(k_i\) of them. Thus every other bundle contains at most
\(k_i+1\) goods of value one, and its \EFone benchmark is at most \(k_i\).
Therefore agent \(i\) is \EFone.

It follows that
$B^*\in\Aefp$. Hence $d(A,\Aefp)=n-1$.
\end{proof}

\section{Round-Robin Repair}\label{app:RR2RR}
Here, we consider the cost of repairing a round-robin allocation to a round-robin allocation, defined in an analogous way to the \EFone repair distance. Specifically, given an initial \RR allocation $A$ and a revised valuation profile $v'$, an allocation $B$ is an \emph{\RR repair} with recourse $\dist(A,B)$, if there is an agent order for which $B$ is an \RR allocation under $v'$. In particular, we shall be interested in the recourse of the \RR repair that follows the same order of agents that was used to produce the initial \RR allocation $A$. 

We show that for two agents, rerunning the same alternating order after one adjacent swap changes the allocation by at most one exchange of goods, so the \RR repair distance is constant (see Theorem~\ref{thm:two-agent-round-robin-stability}). For three or more agents, the same rerun operation can be maximally unstable (Proposition~\ref{prop:rr-three-agents}). 

We first prove the following auxiliary lemma. 


\begin{lemma}
\label{lem:local-two-agent-rr}
Let $q<m$, let $G=\{g_q,\ldots,g_m\}$, and let
$v=(v_1,v_2)$ be a two-agent valuation profile on $G$.
Suppose that round-robin with alternating order starting from agent $1$
selects the goods under $v$ in the order $g_q,g_{q+1},\ldots,g_m$.
Let $B=(B_1,B_2)$ be the resulting allocation.
Let $x=g_q$, let $y$ be the second-highest-ranked good in agent $1$'s
induced tie-broken ranking under $v$, and let $v'$ be obtained from $v$ by
an adjacent swap of $x$ and $y$ for agent $1$.
Let $B'=(B'_1,B'_2)$ be the allocation returned by the same alternating order under $v'$.
Then either $B'=B$, or
\(
        \lvert B_1\mathbin{\triangle}B'_1\rvert
        =\lvert B_2\mathbin{\triangle}B'_2\rvert
        =2.
\)
\end{lemma}
\begin{proof}
An indexed good below is ignored if its index exceeds $m$. If $m=q+1$, the swapped goods are the only goods, and the claim is immediate. Hence assume $m\ge q+2$.

We use the following consequences of the original run. Whenever agent $1$ originally picks $g_{q+2s}$, every good $g_t$ with
$t\ge q+2s+1$ is still available; hence agent $1$ ranks $g_{q+2s}$ above every such $g_t$.
Similarly, whenever agent $2$ originally picks $g_{q+2s+1}$, every good $g_t$ with $t\ge q+2s+2$ is still available; hence agent $2$ ranks $g_{q+2s+1}$ above every such $g_t$.

By construction, $x=g_q$ is agent $1$'s original first choice in the suffix, and $y$ is the good promoted above $x$. Since $y$ is agent $1$'s second-best remaining good before the swap, either agent $2$ takes $y$ immediately in the original run or agent $1$ takes it on
her next turn. Hence, $y\in\{g_{q+1},g_{q+2}\}$.

First suppose that $y=g_{q+2}$. In the rerun, agent $1$ first takes $g_{q+2}$. Agent $2$ then takes either $g_q$ or $g_{q+1}$: among the goods
$g_{q+1},g_{q+2},g_{q+3},\ldots$, agent $2$ originally chose $g_{q+1}$, and $g_{q+2}$ has just been removed. If agent $2$ takes $g_{q+1}$, then agent $1$ next takes $g_q$.
The same three goods have been removed as in the first three picks of the original run, the same agent is next, and the continuation is identical. The allocation is unchanged.

It remains, in this case, to handle the subcase in which agent $2$ takes $g_q$. Both swapped goods have now been removed, so agent $1$'s original and revised rankings agree on all remaining goods. We follow the resulting displacement. For $r\ge1$, consider the state in which it is agent $1$'s turn, agent $1$
has already taken
\(
        g_{q+2},g_{q+4},\ldots,g_{q+2r},
\)
and agent $2$ has already taken $g_q$ and, if $r\ge2$, the goods
\(
        g_{q+1},g_{q+3},\ldots,g_{q+2r-3}.
\)
For $r=1$, this is exactly the state after the first two picks $g_{q+2},g_q$.

In such a state, agent $1$'s next pick can only be one of the existing goods
\(
        g_{q+2r-1},\quad g_{q+2r+1},\quad g_{q+2r+2}.
\)
Indeed, apart from $g_{q+2r-1}$ and $g_{q+2r+1}$, all unselected goods of smaller index than $g_{q+2r+2}$ have already been removed.  If $q+2r+2\le m$, then agent $1$ chose $g_{q+2r+2}$ in the original run after
all goods through $g_{q+2r+1}$ had been removed, so no later-indexed good can
be ranked above $g_{q+2r+2}$; if $q+2r+2>m$, there is no later good to consider.

If agent $1$ takes $g_{q+2r-1}$, then the selected set has caught up with the original run through $g_{q+2r}$. The continuation is identical, and the only exchange is $g_q$ for
$g_{q+2r-1}$. If agent $1$ takes $g_{q+2r+1}$, then agent $2$ next takes $g_{q+2r-1}$: in the original run, agent $2$ chose $g_{q+2r-1}$ while all goods with index at least $q+2r$ were still available. The selected set has then caught up with the original run through
$g_{q+2r+1}$, so the continuation is identical, and the only exchange is $g_q$ for $g_{q+2r+1}$.
Finally, if agent $1$ takes $g_{q+2r+2}$, the same argument shows that agent $2$ next takes $g_{q+2r-1}$, and the same state repeats with $r+1$ in place of $r$.
This repetition cannot continue indefinitely, because the suffix is finite. Hence, the run eventually catches up, and the final allocation differs from the original suffix allocation by exactly one exchange.



Suppose now that $y=g_{q+1}$. In the rerun, agent~$1$ first takes $g_{q+1}$. Agent~$2$'s first rerun choice is one of the existing goods
$g_q,g_{q+2},g_{q+3}$. Indeed, if she does not take $g_q$ or $g_{q+2}$ and $g_{q+3}$ exists, no
later good can be ranked above $g_{q+3}$, because $g_{q+3}$ was her second pick in the original run; if $g_{q+3}$ does not exist, there is no later good to consider.

If agent~$2$ takes $g_q$, then agent~$1$ next takes $g_{q+2}$ if it exists; if agent~$2$ takes $g_{q+2}$, then agent~$1$ next takes $g_q$. In either subcase, the runs have selected the same set of goods and have the
same agent next, unless the suffix has already ended. The continuation is therefore identical, and the allocation changes only by
exchanging $g_{q+1}$ with $g_q$ or $g_{q+2}$.

It remains to consider the case in which agent~$2$ first takes $g_{q+3}$. Agent~$1$ then takes $g_q$. Both swapped goods have now been removed, so agent~$1$'s original and revised
rankings agree on all remaining goods; this creates the one-good displacement.
For $r\ge2$, consider a state in which it is agent~$2$'s turn, agent~$1$ has
already taken $g_{q+1},g_q$ and, if $r\ge3$, the goods
\(
        g_{q+2},g_{q+4},\ldots,g_{q+2r-4},
\)
while agent~$2$ has already taken
\(
        g_{q+3},g_{q+5},\ldots,g_{q+2r-1}.
\)
For $r=2$, this is precisely the state after the picks $g_{q+1},g_{q+3},g_q$.

In such a state, agent~$2$'s next pick can only be one of the existing goods
\(
        g_{q+2r-2},\quad g_{q+2r},\quad g_{q+2r+1}.
\)
Every unselected good with index smaller than $q+2r+1$, other than $g_{q+2r-2}$ and $g_{q+2r}$, has already been removed.
If $q+2r+1\le m$, then agent~$2$ chose $g_{q+2r+1}$ in the original run
after $g_{q+2r-2}$ and $g_{q+2r}$ had been removed, so she cannot rank any
later-indexed good above $g_{q+2r+1}$; if $q+2r+1>m$, there is no later good
to consider.

There are now three possibilities.
If agent~$2$ takes $g_{q+2r-2}$, the selected set has caught up with the
original run through $g_{q+2r-1}$.
The continuation is identical, and the only exchange is $g_{q+1}$ for
$g_{q+2r-2}$.
If agent~$2$ takes $g_{q+2r}$, agent~$1$ next takes $g_{q+2r-2}$.
Agent~$2$ then takes $g_{q+2r+1}$ if it exists, after which the runs
coincide; if it does not exist, the suffix has ended.
The only exchange in this subcase is $g_{q+1}$ for $g_{q+2r}$.

Finally, if agent~$2$ takes $g_{q+2r+1}$, agent~$1$ next takes
$g_{q+2r-2}$, and the same displacement state recurs with $r+1$ in place of
$r$.
The suffix is finite, so this recurrence cannot continue indefinitely.
The runs eventually catch up, and the rerun suffix allocation differs from
the original one by exactly one exchange of goods.
\end{proof}

\begin{table*}[t]
\begingroup
\[
\begin{array}{c|l|l}
\text{agent} & A_i & A'_i \\ \hline
1
& \{g_{6q},g_{6q+2}:0\le q\le \ell-1\}
& \{g_1\}\cup\{g_{6q+3}:0\le q\le \ell-1\}
  \cup\{g_{6q+5}:0\le q\le \ell-2\} \\
2
& \{g_{6q+1},g_{6q+5}:0\le q\le \ell-1\}
& \{g_{6q+2},g_{6q+4}:0\le q\le \ell-1\} \\
3
& \{g_{6q+3},g_{6q+4}:0\le q\le \ell-1\}
& \{g_0,g_{6\ell-1}\}\cup
  \{g_{6q},g_{6q+1}:1\le q\le \ell-1\}.
\end{array}
\]
\endgroup
\caption{Agent bundles in the original and perturbed round-robin allocations.\label{fig:prop22}}
\end{table*}

To prove Theorem~\ref{thm:two-agent-round-robin-stability}, observe that one can run the original and perturbed round-robin algorithms in parallel. If every choice is the same, then $A'=A$. Otherwise, let $q$ be the first turn at which the two runs differ. All earlier choices are identical, and turn $q$ belongs to the agent whose ranking was changed. Then, Theorem~\ref{thm:two-agent-round-robin-stability} follows directly from Lemma~\ref{lem:local-two-agent-rr}.

\begin{theorem}
\label{thm:two-agent-round-robin-stability}
Let $v=(v_1,v_2)$ be a valuation profile, and let $A=(A_1,A_2)$ be the allocation returned by round-robin under $v$. Let $v'$ be obtained from $v$ by one adjacent swap in one agent's tie-broken ranking, and let $A'$ be the allocation returned by rerunning the same round-robin order under $v'$.  
Then
\(
        \dist(A,A')\le 2.
\)
\end{theorem}

\begin{proof}
Run the original and perturbed round-robin algorithms in parallel. If every choice is the same, then $A'=A$. Otherwise, let $q$ be the first turn at which the two runs differ.
All earlier choices are identical, and turn $q$ belongs to the agent whose
ranking was changed.

Let $G^\star$ be the set of goods remaining immediately before turn $q$.
Relabel the goods of $G^\star$, in the order in which the original run selects them from turn $q$ onward, as
\(
        g_q,g_{q+1},\ldots,g_m.
\)
Restrict both profiles to $G^\star$, relabel the changed agent as agent $1$
and the other agent as agent $2$, and delete the common prefix preceding
turn $q$.

Because turn $q$ is the first turn at which the runs differ, neither good in
the adjacent swap has been removed in the common prefix; otherwise the two
profiles would induce the same ranking on $G^\star$.
In particular, $G^\star$ contains at least two goods, so $q<m$.
Moreover, every pairwise comparison other than the comparison between the
swapped goods is unchanged, so the two different choices at turn $q$ are
precisely the swapped goods.
The original run chooses the higher-ranked one, which is therefore the
changed agent's highest-ranked good in $G^\star$.
The other is immediately below it in the original tie-broken ranking and is
still available, so it is the second-highest-ranked good in $G^\star$.
Thus Lemma~\ref{lem:local-two-agent-rr} applies to the two suffix allocations.
Adding back the common prefix does not change the allocation distance, so the
full allocations are identical or differ by one exchange of goods.
In the latter case $\dist(A,A')=2$.
\end{proof}


\begin{proposition}
\label{prop:rr-three-agents}
For every $n\ge 3$ and arbitrarily large sets of goods, there is an additive valuation profile $v$ and a profile $v'$ obtained from $v$ by one adjacent swap in one agent's tie-broken ranking such that the round-robin allocations $A$ under $v$ and $A'$ under $v'$, computed with the same agent order, satisfy
\(
        A_i\cap A'_i=\varnothing
        \text{ for every }i\in \Agents.
\)
Consequently, $\dist(A,A')=m$.
\end{proposition}

\begin{proof} 
We first consider the case of at least four agents as it exhibits a cyclic-shift pattern for all $n\geq4$.

Let $n\ge4$, $m=nk$ with $k\ge2$, and $\Goods=\{g_1,\ldots,g_m\}$.  
Use the agent order $1,2,\ldots,n$.  
Agent $1$'s ranking is $g_1,g_2,\ldots,g_m$.  
For the other agents, set
\[
\begin{aligned}
\succ_i&: (g_{rn+i},g_{rn+i+1})_{r=0}^{k-1},\star
        &&(2\le i\le n-2),\\
\succ_{n-1}&: (g_{rn+n-1},g_{(r+1)n+2})_{r=0}^{k-2},\\
        &\quad g_{kn-1},g_{kn},\star,\\
\succ_n&: (g_{rn+n-1},g_{rn+n-2},\ldots,\\
        &\quad g_{rn+1},g_{rn+n})_{r=0}^{k-2},\\
        &\quad g_{kn},g_{kn-1},\ldots,g_{(k-1)n+1},
\end{aligned}
\]
where $\star$ denotes an arbitrary ordering of goods not displayed.

A round-by-round induction gives the original pick order $g_1,g_2,\ldots,g_m$.
Indeed, at each pick all earlier displayed goods have already been removed, so the displayed next good is the highest remaining displayed good for the agent who is about to pick, and no $\star$-tail is reached.  
Hence
\[
        A_i=\{g_i,g_{n+i},\ldots,g_{(k-1)n+i}\}
        \qquad(1\le i\le n).
\]
After swapping $g_1$ and $g_2$ in agent $1$'s ranking, the same invariant gives
\[
\begin{aligned}
A'_1&=(A_n\setminus\{g_{kn}\})\cup\{g_2\},\\
A'_i&=A_{i+1} \qquad(2\le i\le n-2),\\
A'_{n-1}&=(A_2\setminus\{g_2\})\cup\{g_{kn}\},\\
A'_n&=A_1.
\end{aligned}
\]
Since $n\ge4$, every bundle on the right-hand side uses old columns different
from the owner's old column; hence $A_i\cap A'_i=\varnothing$ for all $i$, so \(\dist(A,A')=m\).

The case of three agents is handled separately.
Let $m=6\ell$, where $\ell>1$, and let
$\Goods=\{g_0,g_1,\ldots,g_{m-1}\}$.
The agent order is $1,2,3$, and the agents' strict rankings begin as
\[
\begin{aligned}
\succ_1&: g_0,g_1,g_2,\ldots,g_{m-1},\\
\succ_2&: (g_{3q+1},g_{3q+2})_{q=0}^{2\ell-1},\star,\\
\succ_3&: (g_{3q+1},g_{3q})_{q=0}^{2\ell-1},\star.
\end{aligned}
\]
The original and the rerun bundles are given in Table~\ref{fig:prop22}. Before the swap, each block $B_q=(g_{6q},\ldots,g_{6q+5})$ is allocated in two rounds as shown in the middle column of Table~\ref{fig:prop21}. After swapping the top two goods in $\succ_1$, the first round gives $(g_1,g_2,g_0)$ to agents $(1,2,3)$; each shifted block $C_q=(g_{6q+3},\ldots,g_{6q+8})$, $0\le q\le\ell-2$, is then allocated as in the right column, followed by the final round $(g_{m-3},g_{m-2},g_{m-1})$.
\begin{table}[h]
\[
\begin{array}{c|c|c}
\text{agent} & \text{from }B_q\text{ before the swap}
              & \text{from }C_q\text{ after the swap} \\ \hline
1 & g_{6q},\,g_{6q+2} & g_{6q+3},\,g_{6q+5} \\
2 & g_{6q+1},\,g_{6q+5} & g_{6q+4},\,g_{6q+8} \\
3 & g_{6q+4},\,g_{6q+3} & g_{6q+7},\,g_{6q+6}.
\end{array}
\]
\caption{Allocation of blocks $B_q$ and $C_q$.\label{fig:prop21}}
\end{table}
Each entry in the right column is disjoint from the corresponding entry in the middle column, so no agent keeps a good.
\end{proof}


\end{document}